\documentclass[final,3p,times,authoryear]{elsarticle}

\usepackage{amsmath}
\usepackage{amssymb}
\usepackage{graphicx}
\usepackage{xcolor}
\usepackage[normalem]{ulem}
\usepackage{mathtools}
\usepackage{lineno}

\journal{Journal of the Mechanics and Physics of Solids}

\begin{document}

\begin{frontmatter}

\title{Endorsing and extending the Kolmogorov approach to randomly rough contacts: distributions and spatial correlations of gap, stress, and displacement}

\author{Martin H. M\"user}
\ead{martin.mueser@mx.uni-saarland.de}
\affiliation{organization={Department of Materials Science and Engineering, Saarland University},
            city={Saarbr\"ucken},
            postcode={66123},
            country={Germany}}

\begin{abstract}
Joe, Barber, and several co-authors formulated a stochastic approach to the contact mechanics of rough surfaces in a series of papers, which builds on Persson's theory in that it maps the contact-mechanics solution to that of a diffusion equation, albeit on the gap rather than the pressure probability distribution function (PDF). 
In this work, we confirm that the new approach, which is based on the solution of a forward and a backward Kolmogorov equation, predicts mean gaps and gap PDFs with an unprecedented precision. 
For example, it correctly reproduces the pressure dependence of true contact area over pressure for medium-sized systems, which then reveals that this ratio stays constant to within one per cent, over several decades in pressure for macroscopic, elastic contacts.
We then extend the approach to the calculation of the  displacement PDF.
By using extreme value statistics, the difference between maximum and mean displacement can be calculated to two-digit accuracy as a function of system size.
From this, the maximum temperature in a simple, sliding interface follows with the same precision at small P\'eclet numbers. 
Moreover, we show how to obtain displacement spectra, from which various real-space autocorrelation functions (ACFs) follow in much the same way as in Persson's theory.
\end{abstract}

\begin{keyword}
contact mechanics \sep randomly rough surfaces \sep gap distribution \sep Kolmogorov equation \sep Persson theory \sep Green's function molecular dynamics
\end{keyword}

\end{frontmatter}

\section{Introduction}
\label{sec:introduction}

Elastic contact mechanics of rough surfaces has a long history.
Formal calculations started with the model by \citet{Greenwood1966PRSA},
who assumed an interface to consist of non-interacting Hertzian-like contact patches. 
\citet{Persson2001JCP} achieved a break through to predictive models with an approach that first ignores all random roughness but then progressively includes their effect at increasingly fine scales. 
His approach, whose centerpiece is the solution of a diffusion equation for the contact pressure with an absorbing boundary condition at small, or in the case of adhesive interactions, scale-dependent negative pressures~\citep{Persson2002EPJE},
allows him to obtain the displacement spectrum.
Various other quantities can be deduced from it, most notably the stored elastic energy from which the load-displacement relation can be deduced~\citep{Persson2007PRL,Persson2008JPCM}.
Persson's theory was successfully compared to rigorous simulations, where the commonly made starting assumptions like linear elasticity or small-slope approximation are implemented by design. 
This includes but is not limited to the prediction of the mean interfacial separation as a function of load~\citep{Almqvist2011JMPS,Prodanov2013TL}, with some restrictions, also for adhesive surfaces~\citep{Carbone2009EPJE}, leakage rates~\citep{Dapp2012PRL}, viscoelastic dissipation~\citep{Scaraggi2015JPCM}, and of the relative contact area, the latter even for correlated~\citep{Zhou2020FME} or deterministic~\citep{Muser2017TLb} roughness.
Most notably it clearly outperformed all descendants
of the Greenwood-Williamson model investigated in the contact-mechanics challenge~\citep{Muser2017TL}.

In a series of recent papers, Joe, Barber, and varying co-authors~\citep{Joe2017TI,Joe2018JMPS,Joe2023JMPS} pursued another statistical approach to the contact mechanics of rough surfaces.
It builds on Persson's theory in that roughness is resolved progressively, with either ascending or descending magnification, in a way that can be cast as a diffusion process~\citep{Joe2026PRE}.   
However, it differs in two central aspects.
First, their approach is concerned with the gap rather than the pressure probability distribution function (PDF), i.e., the new theory assumes the mean gap $\bar{g}$ to be given and computes the resulting mean contact pressure $p_0$, while Persson theory prescribes $p_0$ and deduces $\bar{g}$ or the gap PDF, $\Pr(g)$. 
Second, their diffusion coefficient is not given by the height spectrum of the rough surfaces alone but also depends on the local gap and the expected change of traction with the gap caused by that part of the surface roughness associated with the unresolved wave vectors.  
\citet{Joe2023JMPS} find their approach to reproduce mean gap and gap PDF more accurately than Persson's theory, most notably when compared to the contact-mechanics-challenge data. 

The new theory, which \cite{Joe2026PRE} termed Kolmogorov theory because it can be cast as a Kolmogorov backward and a Kolmogorov forward equation, is so far limited to the prediction of mean gap and gap PDFs, but does not provide spectral properties or displacement PDFs.
Both, however,  contain useful information.
For example, the displacement spectrum, which is the gap minus the height spectrum minus, allows estimates on typical contact pressures in sliding contacts to be made.
Moreover, the displacement PDF allows the maximum temperature in a contact at small Péclet numbers to be deduced, since their Fourier transforms are proportional to each other. 
Another deficiency to be overcome is that \cite{Joe2017TI,Joe2018JMPS,Joe2026PRE} motivate their work by criticizing Persson's corrections to weight function but have so far failed to provide a replacement for a scale-dependent contact area, which, however is needed to compute scale-dependent quantities, such as scale-dependent contact pressures.  
Last but not least, both Persson and Kolmogorov predict the mean gap to diverge, which, however,  is bound by the maximum minus the mean height of the rough indenter in any finite system. 

In this work, we scrutinize to what extent the strong claims made on the accuracy of the Kolmogorov theory are justified.
However, the main aim is to extend the theory such that more quantities can be deduced from it than currently possible.
This includes, the computation of contact pressures as well as contact area, spectral features but also displacement PDFs including an estimator for the system-size dependent maximum displacement, which, can be related to the flash temperature. 

\section{Theory}
\label{sec:theory}

\subsection{Basic model and conventions}
\label{sec:model}

We consider what could be called the standard model of linear contact mechanics:
All elasticity, which is approximated as linear, is mapped to one side of the interface and lumped into an effective contact modulus $E^*$, all roughness to the other side in terms of a combined height $h(\mathbf{r})$, which depends on the in-plane coordinate $\mathbf{r}=(x,y)$~\citep{Maugis2000book,Barber2018book}.
The (mean) surface normals are parallel to the $z$-direction and the system is infinitely large in the $xy$-plane, which modelers emulate with periodic boundary conditions.  
Surfaces interact with a non-overlap constraint, which can be approximated through a steep overlap-interaction penalty. 
The mean pressure with which the rigid indenter squeezes against the compliant counterface is the nominal contact pressure $p_0$. 

In the simplest variant, the contact is assumed to be frictionless, in which case it suffices to follow the normal displacement of the elastic body $u(\mathbf{r})$.
In this case, the elastic energy of the deforming body can be cast as
\begin{equation}
    V_\text{ela} =  \frac{1}{A}\sum_{\mathbf{q},q\ne 0} \frac{qE^*}{4} \vert \tilde{u}(\mathbf{q})\vert^2.
\end{equation}
Here we use the Fourier transform convention
$\tilde{f}(\mathbf{q}) = \int_A d^2r\, f(\mathbf{r}) \exp(\mathrm{i}\, \mathbf{q}\cdot \mathbf{r})$ or 
$\tilde{f}(\mathbf{q}) = \Delta A \sum_n f(\mathbf{r}_n) \exp(\mathrm{i}\, \mathbf{q}\cdot \mathbf{r}_n)$ for discrete systems, 
allowing us to seamlessly transition between discrete and continuous Fourier representations, e.g., via $\frac{1}{A}\sum_\mathbf{q} \to \frac{1}{(2\pi)^2}\int d^2q $.
We note that any wavevector $\mathbf{q}$ or wavenumber $q = \vert \mathbf{q} \vert$ dependent quantity is indicated by a tilde, including spectra, which in conventional literature often lack the tilde.

The cross spectral density of two fields $f$ and $g$ is defined as 
\begin{equation}
    \tilde{C}_{fg}(q) = \frac{1}{A} \left\langle  \tilde{f}^*(\mathbf{q}) \tilde{g}(\mathbf{q}) \right\rangle,
\end{equation} where $\langle ... \rangle$ denotes an expectation value for a given (magnitude of) $\mathbf{q}$. 
The inverse two-dimensional Fourier transform of $\tilde{C}_{fg}(q)$ becomes the cross-correlation function ${C}_{ff}(\Delta \mathbf{r}) = \langle f(\mathbf{r})f(\mathbf{r}+\Delta \mathbf{r})\rangle$ by virtue of the Wiener-Khinchin theorem.
For $f = g$, $\tilde{C}_{ff}(\mathbf{q})$ is called the spectrum of the field $f$, while  ${C}_{ff}(\Delta \mathbf{r})$ is the autocorrelation function (ACF) of the field $f$. 
Any function expressed in Fourier space will be denoted with a tilde and carry the argument $\mathbf{q}$ or for spectra with isotropic properties its magnitude $q$.
Omitting the tilde implies a real space representation, e.g., $f(\mathbf{r})$ or simply the field $f$ free of representation, such as the kets in the quantum-mechanical bracket representation.  
Similar comments apply to other fields, most notably the elastic displacement field $u$, the interfacial separation or gap $g = u-h$, the contact pressure $p$, and the temperature field $T$.

In this work, the elastic displacement is evaluated to the mean height of the counterface, which is set to zero. 
This way, the local $z$-position of the elastic body's surface is simply given by $u(\mathbf{r})$.
Mean values are indicated by a bar, e.g., $\bar{h} \equiv 0$ so that $\bar{u}=\bar{g}$, while the suffices std and rms express the standard deviation or root-mean-square average of the pertinent variable, respectively. 
Note that the reference configuration, for which $u=g=0$, violates the non-overlap condition.
More importantly, knowing the displacement spectrum allows the pressure spectrum to be calculated via 
\begin{equation}
\tilde{C}_{pp}(\mathbf{q}) = \left( \frac{qE^*}{2}\right)^2 \tilde{C}_{uu}(\mathbf{q}).
\end{equation}

We assume ideal random roughness, in which the complex $\tilde{h}(\mathbf{q})$ have random phases.
The shape of the height spectrum is assumed to be isotropic and to be of the following forms
\begin{equation}
\label{eq:spectrum}
    \tilde{C}_{hh}(q) = \tilde{C}_{hh}(q_\text{r})\ \Theta(q_\text{s}-q)\times
    \begin{cases}
        \left(q/q_\text{r}\right)^{-2(1+H)}\,\Theta(q-q_\text{r}) & \text{cut-off} \\[2pt]
        \left[1+\left(q/q_\text{r}\right)^2\right]^{-(1+H)} & \text{smooth roll-off} \\[2pt]
        \min\left\{1,\left(q/q_\text{r}\right)^{-2(1+H)}\right\} & \text{hard roll-off}
    \end{cases},
\end{equation}
where $H$ is the Hurst exponent, $q_\text{r}$ the roll-off wavenumber, and $q_\text{s}$ the wavenumber at the short-wavelength cutoff.
The smooth cut-off is also known as the K-correlation model~\citep{Palasantzas1993PRB}.

The default height spectrum investigated in this work assumes a hard roll-off, $H = 0.8$, a linear system size of $L = 8\, \lambda_\text{r}$ with the roll-off wavelength $\lambda_\text{r,s}=2\pi/q_\text{r,s}$, and $\lambda_\text{r}/\lambda_\text{s}=125$.
For this system, $h_\text{std}$  assumes the values of 
$0.0434$, $0.0174$, and $0.00922$ in units of $\lambda_\text{r}$ for 
$H=0.8$, 0.5, and 0.3, respectively, if the root-mean-square height gradient is set to $G = 1$. 

Finally, we note that the elevation of surface displacement above its mean is proportional to the that of temperature above its mean, if the rate at which heat flows into the body is proportional to the local pressure, while the heat flow does not move relative to the body.
This case can pertain either to a static contact with a local heat flow $j=c_\text{h}p$ into the solid~\cite{Barber1970IJHMT}, or to a sliding contact, where a stiff, rough, and heat-conducting indenter slides past a compliant but smooth and heat-insulating counterbody with at a steady-state velocity $v$.
In this case, $c_\text{h}=\mu v$ when neglecting so-called coupling~\citep{Dundurs1969JAM,Pastewka2026TI} and any temperature dependence of materials properties including contact modulus, thermal conductance, and density. 
Under these conditions, 
\begin{equation}
\label{eq:relation_T_and_press}
\tilde{T}(\mathbf{q},\mathbf{v}) = \frac{c_\text{h}}{\kappa_Q} \frac{\tilde{p}(\mathbf{q})}{q}, 
\end{equation}
where 
$\kappa_Q$ is the heat conductivity. 
Under these conditions, using $\tilde{p}(\mathbf{q})=qE^*\tilde{u}(\mathbf{q})/2$
\begin{equation}
\frac{u(x,y)-\bar{u}}{h_\text{std}} = 
\frac{T(x,y)-\bar{T}}{T_\text{std}}
\quad\text{with}\quad
T_\text{std} = \frac{c_\text{h}E^*}{2\kappa_Q}\,h_\text{std}
\end{equation}
follows so that the maximum surface excess temperature is
\begin{equation}
\label{eq:T_max}
\Delta T_\text{max} \equiv T_\text{max} - \bar{T} = \frac{c_\text{h}E^*}{2\kappa_Q} \,\left({h_\text{max}-\bar{g}}\right).
\end{equation}
In other words, knowing the (system-size dependent) maximum height and the mean gap allows the low-Péclet number maximum temperature in a contact to be deduced, of course, merely within the linear approximations invoked in the theory, which, however are standard leading-order assumptions. 

\subsection{Maximum height in finite systems}
\label{sec:max_height}

As just discussed above, see also Eq.~\eqref{eq:T_max}, the maximum height determines the maximum surface excess temperature in the limit of small Péclet numbers, which is why its expectation value is useful to know. 
As a reminder, we assume $\bar{h} \equiv 0$ by definition so that $\langle h_\text{max}\rangle=-\langle h_\text{min}\rangle$ and call randomness \textit{ideal} when the Fourier coefficients of the height profile $\tilde{h}(\mathbf{q})$ have a random phase, which implies Gaussianity in the height distribution $\Pr(h)$ for sufficiently large $L/\lambda_\text{r}$.
Although  $h_\text{max}$ diverges in the thermodynamic limit, its divergence is extremely slow, as is shown hereafter.
This matters for predictions of the mean gap at very small pressure, where both Persson and Kolmogorov theory yield a (square-root) logarithmic divergence of the mean gap, $\bar{g} = \langle u(\mathbf{r})-h(\mathbf{r})\rangle$, instead of a value bounded by $h_\text{max}$.  

A new extreme value of the height field is assumed to arise only beyond a distance $\Delta r$ from a given one, namely where the height-difference autocorrelation function has closely approached its plateau.
For $H=0.8$, this happens near $\Delta r = 1/q_\text{r}$~\citep{Muser2018JMPS}, which motivates the estimate of $N_\text{ev}={c_H^2}q_\text{r}^2A_0$ as the number of extreme values on an area $A_0$, where $c_H$ is a parameter of order unity, which depends on $H$ but also on other details of the height-spectrum.
Extreme value statistics then predict a mean value of 
$\left\langle \Delta h_\text{max} \right\rangle \equiv \langle h_\text{max} - h\rangle \simeq {\sqrt{2\ln N_\text{ev}}}\, h_\text{std}$.
For ideal height roughness, we therefore estimate 
\begin{equation}
\langle h_\text{max}-h_\text{min}\rangle \approx 4 \sqrt{\ln\!\left(c_H\, q_\text{r}L\right)}\, h_\text{std}.
\end{equation}

\begin{figure}[hbtp]
    \centering
    \includegraphics[width=0.5\linewidth]{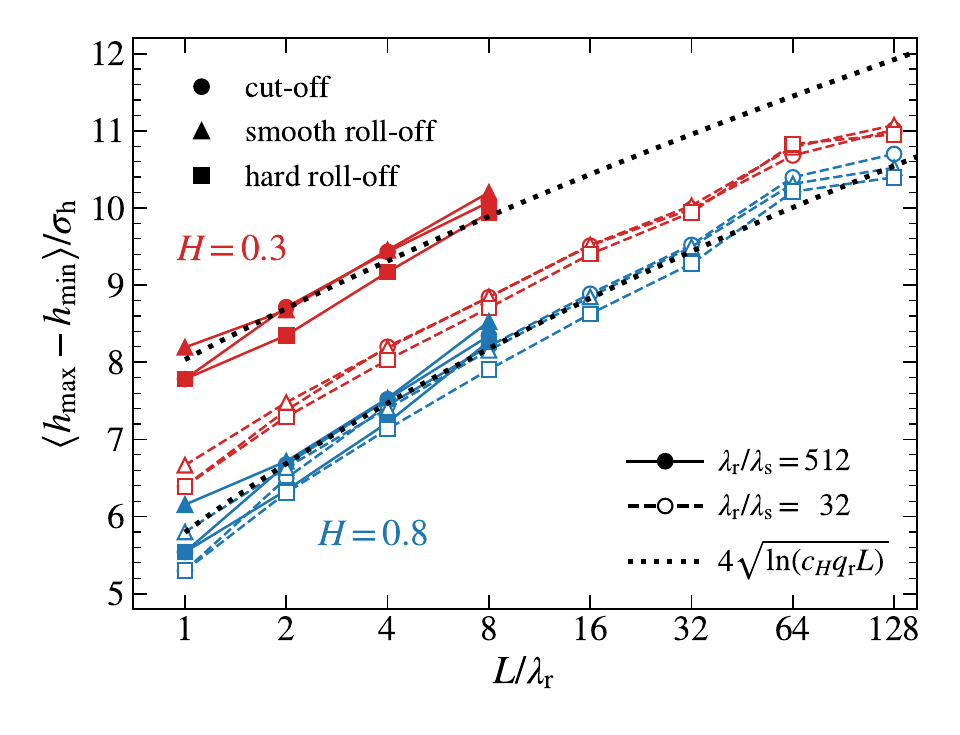}
    \caption{Expected difference between maximum and minimum height for randomly rough surfaces normalized to the rms-height, $\langle h_\text{max}-h_\text{min}\rangle/h_\text{std}$ as a function of the ratio of system size $L$ and roll-off wavelength ${\lambda_\text{r}}$ and two different Hurst exponents $H$, $H=0.3$ in red and $H=0.8$ in blue. The functional forms for the height spectrum are indicated by symbols. {Estimates were averaged over 256 samples, yielding error bars of roughly one third of the symbol size.} Lines connecting symbols are drawn to guide the eye. {The black dashed lines are drawn with $c_H=1.3$ for $H=0.8$ and $c_H=9.0$ for $H=0.3$.} }
    \label{fig:hmax_H0_8}
\end{figure}

Fig.~\ref{fig:hmax_H0_8} confirms this estimate to be accurate for different spectral forms (cutoff and hard as well as smooth roll-off).
The shown data is consistent with $c_H=1.3$ for $H=0.8$, which can be seen as a generic Hurst exponent, and with $c_H=9.0$ for $H=0.3$. 
For small $H$, sensitivity to the $\lambda_\text{r}/\lambda_\text{s}$ ratio is noticeably larger than for large $H$.
This is readily rationalized because smaller $H$ shifts the weighting of height moments toward smaller $q$. 
In that case, the $\lambda_\text{r}/\lambda_\text{s}\to\infty$ limit is reached only slowly. 

Simulations commonly set up $1 \leq L/\lambda_\text{r} \lesssim 8$ and in the extreme case $L/\lambda_\text{r}=32$.
Experimental values spread noticeably in $\lambda_\text{r}$ and also in $L/\lambda_\text{r}$.
For instance, $\lambda_\text{r}\lesssim 1$~cm for asphalt but of order 0.1~mm for grit-blasted or shot-peened surfaces, where $\lambda_\text{r}$ is set by the size of the individual impact craters.  
In a tire-rubber contact with a linear dimension of order cm, there might be only one extreme peak in contact.
Sandblasted or highly machined surfaces might have small $\lambda_\text{r}$ allowing $L/\lambda_\text{r}$ to be large. 
However, even if that ratio were as large as 1,000, $\langle h_\text{max}-h_\text{min} \rangle/h_\text{std}$ would rise only to 12, compared with the 8 already reached at $L/\lambda_\text{r}=8$.
Of course, real surfaces generally carry some deterministic profile in addition to random roughness.
Nonetheless, the numbers just stated provide an order-of-magnitude estimate. 

\subsection{Persson's contact mechanics theory}
We here summarize those aspects of Persson's contact mechanics theory~\citep{Persson2001JCP,Persson2007PRL,Persson2008JPCM} that are most needed for the fields of interest in this work. 
To this end, the Fourier transform of the compressive stress {is} estimated using Persson's contact mechanics theory, whose excellent applicability for the investigated class of problems is well documented with rigorous, numerical simulations~\citep{Almqvist2011JMPS,Dapp2014JPCM,Muser2017TL}.
For a tutorial introduction to the relevant aspects, we refer to a pedagogical work by Xu \textit{et al.}~\citep{Xu2024IJSS} and to a condensed introduction in the Appendix~A in~\cite{Prodanov2013TL}.

The most important {result} of the theory to be used here is that the relative contact area at a nominal pressure $p_0$ is given by 
\begin{equation}
\label{eq:area_of_g_bar} P(p_0,q)=\operatorname{erf}\left(\frac{\sqrt{2}\, p_0}{E^*G(q)}\right),
\end{equation} 
under the assumption that only roughness up to wavevector $q$ is resolved, while shorter wavelength roughness is ignored.
Here, $G(q)$ is the resolution- or scale-dependent root-mean-square gradient of the surface:
\begin{equation}
G^2(q) = \frac{1}{(2\pi)^2}\int_0^q \!\mathrm{d}^2q'\; {q'^2\, \tilde{C}_{hh}(q')}. 
\end{equation}

Eq.~\eqref{eq:area_of_g_bar} can be used to evaluate the displacement spectrum, the idea being that only the $P(p_0,q)$'s fraction of the height spectrum turns into displacement spectrum, $\tilde{C}_{uu}(q)$.
This in turn can be readily converted into the elastic deformation energy, or, importantly for this work, the pressure spectrum $\tilde{C}_{pp}(q)$.

It turns out that a slightly modified weight function proves more accurate than $P(p_0,q)$ itself~\citep{Yang2008JPCM}, i.e.,
\begin{equation}
W = P\, \left(\gamma + (1-\gamma)P^2\right)
\end{equation}
with $\gamma \approx 0.4$ often used in the construction of an effective displacement spectrum
\begin{equation}
\label{eq:uu_from_hh_by_persson}
\tilde{C}_{uu}(p_0,q) = W(p_0,q) \tilde{C}_{hh}(q).
\end{equation}
The reason for the need of the correction is that the root-mean-square gradient averaged over the real contact can differ from that of the nominal contact area and using $\gamma\ne 1$ effectively accounts for that.
In fact, when evaluating $G$ only over the true contact, Persson theory can be successfully applied to surfaces with random correlated noise~\citep{Zhou2020FME} all the way to deterministic indenters~\citep{Muser2017TLb}, including Hertz indenters. 
We previously found $\gamma=0.35$ to reproduce the dependence of the mean interfacial separation, or gap, on reduced pressure, $\bar{g}(p_0^*)$ ~\citep{Muser2021TL} the most accurately.

Since knowledge of the displacement spectrum allows the elastic deformation energy to be computed, the mean displacement can be calculated implicitly as a function of pressure by equating the work done by the external load with the elastic energy stored in the elastic {body}~\citep{Persson2007PRL}
\begin{equation}
\label{eq:u_from_p_0}
\int_{\bar{u}(p_0)}^{h_\text{max}}\! \mathrm{d}z \  p(z) = 
\frac{E^*}{4} \int\! \mathrm{d}^2q \; q \ \tilde{C}_{uu}(p_0,q).
\end{equation}

At low pressures, this relation can be approximated as~\citep{Yang2008JPCM}
\begin{equation}
\bar u = u_{0}\,\ln\!\left(\frac{\beta E^{*}}{p_0}\right),
\end{equation}
where we refer to the original theory for the computation of the constants $u_0$ and $\beta$.
Their values do not matter here, because all comparisons to Persson theory made in this work are numerical in nature. 
However, we do wish to point out that the gap increases logarithmically with falling pressure. 

The close agreement of numerical data with this theory, see, e.g., Refs.~\citep{Yang2008JPCM,Almqvist2011JMPS,Prodanov2013TL,Muser2017TL}, may well be seen as one of the most impressive achievements in contact mechanics. 
Nonetheless, its application to finite systems might benefit from including finite-size effects into the theory, which prevent real systems from developing a divergent gap at extremely small pressures.
\cite{Almqvist2011JMPS} ascribe the deviation between their theory and simulations at small pressure to the finite size of the simulated systems and argue that it should diverge in the thermodynamic limit. 
However, conducting a size-dependence analysis of the mean-gap on load, \cite{Muser2021TL} challenged this expectation and argued that \textit{new improvements to the theory may have to be identified} at very low pressure. 

One reason why Persson's contact-mechanics theory becomes inaccurate at extremely small pressures is that the root-mean-square (rms) height gradient $G$ averaged over true contact approaches zero when contact takes place only in the highest asperity or at the tops of a few distant high asperities.
However, as mentioned earlier, Eq.~\eqref{eq:area_of_g_bar} predicts contact area much more accurately when $G$ is averaged over the true rather than the apparent contact area~\citep{Muser2017TL,vanDokkum2018TL,Zhou2020FME}.
When contact is made at marginally positive load, the indenter first interacts with the highest asperity, which at the highest resolution and lowest pressure generally corresponds to a Hertzian geometry.
As the pressure increases, the contact unfolds in different ways depending on whether $L = \lambda_\text{r}$ or $L \gg \lambda_\text{r}$.
In the first case, the contact patch at the highest asperity should quickly develop into a fractal object, whose contact stiffness $k_\text{c}\equiv dp_0/d\bar{u}$ was shown to obey a modified version of Persson's theory~\citep{Pastewka2013PRE}. 
However, the absolute value of the displacement was not addressed. 
In the second case, for sufficiently large $L \gg \lambda_\text{r}$, peaks far away from the highest point make contact first before the highest patch adopts a fractal structure. 
Predicting a proper $\bar{u}(p_0)$ dependence would then require knowledge about when and where the second and third contact patches form. 
In any event, since the crossover between approximate theory and exact treatment will be smooth rather than a harsh $\min(\bar{g},h_\text{max})$ transition, the theory must fail already at pressures  slightly above the threshold where $\bar{g}$ is predicted to reach $h_\text{max}$ upon decreasing pressure. 

\subsection{Kolmogorov theory of rough surfaces}
\label{sec:kolmogorov}

Joe, Barber, and varying co-authors~\citep{Joe2017TI,Joe2018JMPS,Joe2023JMPS} pursued a statistical approach to the contact mechanics of rough surfaces, which is similar in spirit to Persson's theory in that their approach can also be cast as a diffusive process, in which the inclusion of ever finer details in the roughness spectrum effectively leads to a broadening of a probability distribution function (PDF) with increasing resolution~\citep{Joe2026PRE}. 
However, it differs in two central aspects.
First their approach is concerned with the gap rather than the pressure PDF, i.e., the new theory assumes the mean gap to be given and computes the resulting force, while Persson theory prescribes the mean pressure and deduces the gap. 
Second, their diffusion coefficient is not given by the height spectrum of the rough surfaces alone but also depends on the local gap and the expected change of traction with the gap caused by that part of the surface roughness associated with the unresolved wave vectors.  
Central to both theories is to associate the spectrum with a diffusion coefficient
\begin{equation}
D_h(q) = \frac{q\, \tilde{C}_{hh}(q)}{4\pi},
\end{equation}
which indicates by how much the height variance (mean square diffused distance) increases with  the wave vector $q$ of the resolved roughness features, playing the role of time. 
In the new theory, which Joe recently called Kolmogorov theory~\citep{Joe2026PRE}, a height undulation $\tilde{h}(q)$ produces only a gap undulation $\tilde{h}(q)/f(g,q)$, where
\begin{equation}
f(g,q) = 1 - \frac{2}{qE^*}\frac{\partial p(g,q)}{\partial g}
\end{equation}
exceeds unity for repulsion and is less than unity for adhesion, when a finite-range traction (effectively caused by the height-undulation with unresolved wavevector $q'>q$) acts between indenter and elastic body~\citep{Muser2008PRL,Joe2017TI,Zhou2026TI}, leading to a gap-diffusion coefficient of
\begin{equation}
\label{eq:diff_g}
D_g(g,q) = \frac{D_h(q)}{f^2(g,q)}.
\end{equation}

Assuming $p(g,q)$ is known, $p(g,q-dq)$ is given by
\begin{align}
\label{eq:coarser_pressure}
p(g,q-dq) \approx  \int dg' \, \mathcal{G}\left(g-g', 0, \sigma\right) \ p(g',q), 
\end{align}
where $\mathcal{G}(x,\mu,\sigma)$ is a Gaussian with mean $\mu$ and standard deviation $\sigma = \sqrt{2\,D_g(g,q)\ dq}$.
Expanding Eq.~\eqref{eq:coarser_pressure} then leads to the backward Kolmogorov equation
\begin{equation}
\label{eq:backward_kolmogorov}
    \frac{\partial p(g,q)}{\partial q} = -\,D_g(g,q)\,\frac{\partial^2 p(g,q)}{\partial g^2},
\end{equation}
where the initial condition for $p(g,q_\text{max})$ is the microscopic traction law $p_\text{mic}(g)$, which may well be hard-wall repulsion.
The solution of Eq.~\eqref{eq:backward_kolmogorov} yields the $p_0(g)$ dependence. 
How to produce the gap distribution function is described next. 

The effective contact pressure at a given gap resulting from height modes with wavenumber $q'$ exceeding the current resolution $q$ is
\begin{equation}
    p(g,q) = \int_{g_\text{min}}^\infty dg' \ \Phi(g'|g; q, q_\text{max})\ p_\text{mic}(g'), 
\end{equation}
where the lower integration bound $g_\text{min}\equiv 0$ for hard-wall interactions, while $q_\text{max}$ is the short-wavelength cutoff $q_\text{s}$ for randomly rough surfaces. 
Thus, the conditional probability for a gap $g$ given a mean gap $\bar{g}$,
$\Phi(g|\bar{g};q_0,q)$ when roughness between $q_0$ and $q$ is resolved, obeys the diffusion equation
\begin{equation}
\label{eq:kolmogorov_forward}
\frac{\partial \Phi(g|\bar{g};q_0,q)}{\partial q} =
\frac{\partial^2}{\partial g^2}\Big[ D_g(g,q)\,\Phi(g|\bar{g};q_0,q) \Big].
\end{equation}
This is a Kolmogorov forward equation obeying the initial condition
\begin{equation}
\Phi(g|\bar{g};q_0,q_0) = \delta(g-\bar{g}).
\end{equation}

\subsection{Low-pressure asymptote of the Kolmogorov theory}
At very low pressures, the gap undulations closely follow the height undulations, so that $D_h \approx D_g$.
The backward equation then loses its non-linearity and can be solved in closed form.
Substituting
\begin{equation}
\label{eq:tau_backward}
\tau(q) \equiv \int_q^{q_\text{max}}\!\! dq'\, D_h(q') ,
\qquad d\tau= -D_h\,dq ,
\end{equation}
where the {``time''} $\tau$ is {nothing but half the height variance carried by all undulations with wavenumbers exceeding $q$}, into Eq.~\eqref{eq:backward_kolmogorov} turns {the latter} into an ordinary diffusion equation, 
\begin{equation}
\frac{\partial p}{\partial \tau} = \frac{\partial^2 p}{\partial g^2} .
\end{equation}

The effective traction law is therefore the microscopic one convolved with a
Gaussian whose standard deviation is exactly $h_\text{std}$.
Approximating the non-overlap traction with 
\begin{equation}
\label{eq:p_mic_for_small_p}
p_\text{mic}(g) = \alpha\, G_\text{r}\, E^*\, \Theta(-g) ,
\end{equation}
where $\alpha$ is the height of the step in units of {$G_\text{r}E^*$}, with $G_\text{r} \equiv q_\text{r}h_\text{std}$ the gradient that the surface would have if all its roughness sat at the roll-off wavenumber, so that 
\begin{align}
\label{eq:low_p_convolution}
\frac{p(\bar{g}, q_0)}{G_\text{r}\, E^*} & \approx \alpha\,\int_{-\infty}^{0}\!\! dg'\,
   \mathcal{G}\big(g'-\bar{g},0, \,{h_\text{std}}\big)\,  \\
 & = \frac{\alpha}{2}\, \mathrm{erfc}\!\left(\frac{\bar{g}}{\sqrt{2}\,h_\text{std}}\right) ,
\end{align}
where $(-\infty,0]$ is simply the domain on which $p_\text{mic}$ is non-zero.

A problem of the low-pressure treatment is that the approximation $D_g \approx D_h$ required us to introduce a fudge factor $\alpha$, which the asymptotic treatment does not supply.
However, when {the analytical treatment presented here is compared} to the numerical solution of the full theory, which determines the {$D_h/D_g$} ratio from numerical solutions of the Kolmogorov equations, it turns out that $\alpha$ is relatively insensitive to the details of the spectrum, except for the Hurst exponents.
Specifically, for the three combinations of $(L/\lambda_\text{r}, \lambda_\text{r}/\lambda_\text{s}) =$
(8, 125), (1, 1024), and (1, 4096), we obtain
$\alpha(H=0.8) =$ {$0.47$, $0.68$, and $0.68$}, respectively, and similarly 
$\alpha(H=0.5) = {0.74}$, ${1.26}$, and ${1.31}$ as well as 
$\alpha(H=0.3) = {1.28}$, ${2.96}$, and ${3.71}$ when reading off $\alpha$ at $p_0 = 0.05 G_\text{r} E^*$.
We finally note that other observables, in particular those sensitive to local properties like contact area and contact pressure, may call for a different non-dimensionalization, in which case the prefactor in Eq.~\eqref{eq:p_mic_for_small_p} has to be adjusted accordingly.
Inverting Eq.~\eqref{eq:low_p_convolution} yields
\begin{align}
\label{eq:gap_of_load_kolmogorov}
    {\bar{g}} & = {\sqrt{2}\, h_\text{std}\,
      \mathrm{erfc}^{-1}\!\left(\frac{2p_0}{\alpha G_\text{r} E^*}\right)} \\
    & \approx {h_\text{std}
      \sqrt{2\ln\!\left(\frac{\alpha G_\text{r} E^*}{2p_0}\right)}} .
      \label{eq:gap_of_load_kolmogorov_asymptote}
\end{align}
The functional form was originally proposed by \citet{Joe2022TL} and motivated from bearing-area models.
The reason why it works here is that the height profile at scales exceeding $\lambda_\text{r}$ is essentially white noise and points of contact are very distant from each other. 
This leads to a much weaker coupling between asperities than at scales where height fluctuations are still coupled. 

\subsection{Displacement spectrum, pressure PDF, and contact area}
\label{sec:gap-spectrum}

The height undulation of amplitude $\tilde{h}(q)$ produces a gap undulation of amplitude $\tilde{h}(q)/f(g,q)$.
The expectation value of $\tilde{C}_{gg}(q)$ follows from an average of the squared weighting factor, $1/f^2(g,q)$ over all gaps, i.e., 
\begin{equation}
\label{eq:gap_spectrum}
    \tilde{C}_{gg}(q) = \left\langle \frac{1}{f^2(g,q)} \right\rangle_{\!g} \tilde{C}_{hh}(q),
    \qquad
    \left\langle X \right\rangle_{\!g} \equiv \int\! dg\; \Phi(g|\bar{g};q_0,q)\, X(g,q) ,
\end{equation}
where $f(g,q)$ is produced by the backward equation, Eq.~\eqref{eq:backward_kolmogorov}, and $\Phi(g|\bar{g};q_0,q)$ by the forward equation, Eq.~\eqref{eq:kolmogorov_forward}.

The displacement spectrum can be directly deduced from the gap spectrum via
{$\tilde{C}_{uu} = \tilde{C}_{hh} + \tilde{C}_{gg} - 2\tilde{C}_{hg}$, where $\tilde{C}_{hg} = \left\langle 1/f(g,q) \right\rangle_{\!g}\tilde{C}_{hh}(q)$,}
because {$g = u-h$}, $\bar{h}=0$, and a height undulation $\tilde{h}(q)$ produces the gap undulation $-\tilde{h}(q)/f(g,q)$. 
Consequently, 
\begin{equation}
\tilde{C}_{uu}(\mathbf{q}) = \left\langle {\left[\frac{1}{f(g,q)}-1\right]^2}  \right\rangle_{\!g} \tilde{C}_{hh}(\mathbf{q}),
\end{equation}
from which other spectra, in particular that for the pressure, and, the mixed pressure-displacement spectral density follow, the latter being important in the context of mean-contact temperature estimates. 

In Persson theory, the fraction $\tilde{C}_{uu}(q)/\tilde{C}_{hh}(q)$ can be interpreted as a scale-dependent contact area.
This motivates our first estimator for the relative contact area at the finest resolved scale:
\begin{equation}
a_\text{r}^{(1)} = \left\langle {\left[\frac{1}{f(g,q_\text{s})}-1\right]^2}  \right\rangle_{\!g}.
\end{equation}

Another estimator can be constructed from the gap distribution function, which implicitly turns into a contact-pressure distribution function, $\Pr(p)$:
\begin{equation}
a_\text{r}^{(2)} = \int_{\varepsilon_p GE^*}^\infty \mathrm{d}p \Pr(p).
\end{equation}
Here, the precise choice of the lower integration bound $\varepsilon_p$ depends on the traction law. 
Three different options were initially considered for this study
\begin{align}
\label{eq:overlap potential}
    p_\text{mic}(g) = \frac{GE^*}{\varepsilon_g} \times
    \begin{cases}
        \Theta(-g) & \text{linear overlap potential} \\
        -g\,\Theta(-g)/h_\text{rms} & \text{harmonic overlap potential} \\
        \varepsilon_{g}\exp(-g/\varepsilon_gh_\text{rms}) & \text{exponential overlap potential},
    \end{cases}
\end{align}
where we chose to write the prefactor as $GE^*/\varepsilon_g$, since a typical contact pressure is of order $GE^*$, as is easily deduced from Persson's theory. 
Importantly, each of the microscopic traction laws asymptotically approach the non-overlap constrained as $\varepsilon_g \to 0$, i.e., $p(g> 0)\to 0$ and $p(g<0) \to \infty$ for $\varepsilon_g\to 0$.
The harmonic overlap achieves this with $p(g=0)=0$, while the exponential repulsion yields $p(g=0) = GE^*$, irrespective of $\varepsilon_g$ guaranteeing that $p(g=0)$ is a typical contact pressure at any value of $\varepsilon_g$, implying that $\varepsilon_p$ should be marginally positive. 
The linear overlap potential can be dismissed, as it effectively represents a plasticity model with a predetermined relative contact area of $a_\text{r} = \varepsilon_\text{g}p_0^*/GE^*$.
In addition, due the traction discontinuity at a zero gap, numerical instabilities can occur in finite-difference based solutions of the Kolmogorov equation. 
Interestingly, for the exponential repulsion, the pressure distribution does not depend on the prefactor,  because rescaling it induces merely a rigid translation of the displacement and thus of the gap field. 
Moreover, \cite{Campana2006PRB} showed that an exponential traction law quickly approaches the correct stress profile of a non-overlap Hertzian indenter. 
Generally, prefactors to the microscopic traction laws can be set differently than in Eq.~\eqref{eq:overlap potential}, as long as they obey the requested limits. 

Both of the two remaining microscopic traction laws have their pros and cons. 
The harmonic overlap potential allows contact and non-contact to be easily discriminated, while the lower integration bound $\varepsilon_p$ can simply be set to zero. 
However, its use will underestimate the gap unless correction measures are taken.
The exponential microscopic traction law causes opposite problems:
It requires no gap corrections for a well-chosen prefactor, since the non-contact repulsion compensates for the contact repulsion being too small. 
However, choosing the lower integration bound $\varepsilon_p$ is somewhat ambiguous.
We found setting $\varepsilon_p = \varepsilon_g$ to produce unsatisfactory results and then opted for $\varepsilon_p = \sqrt{\varepsilon_g}$.

\begin{figure}[hbtp]
    \centering
    \includegraphics[width=0.75\linewidth]{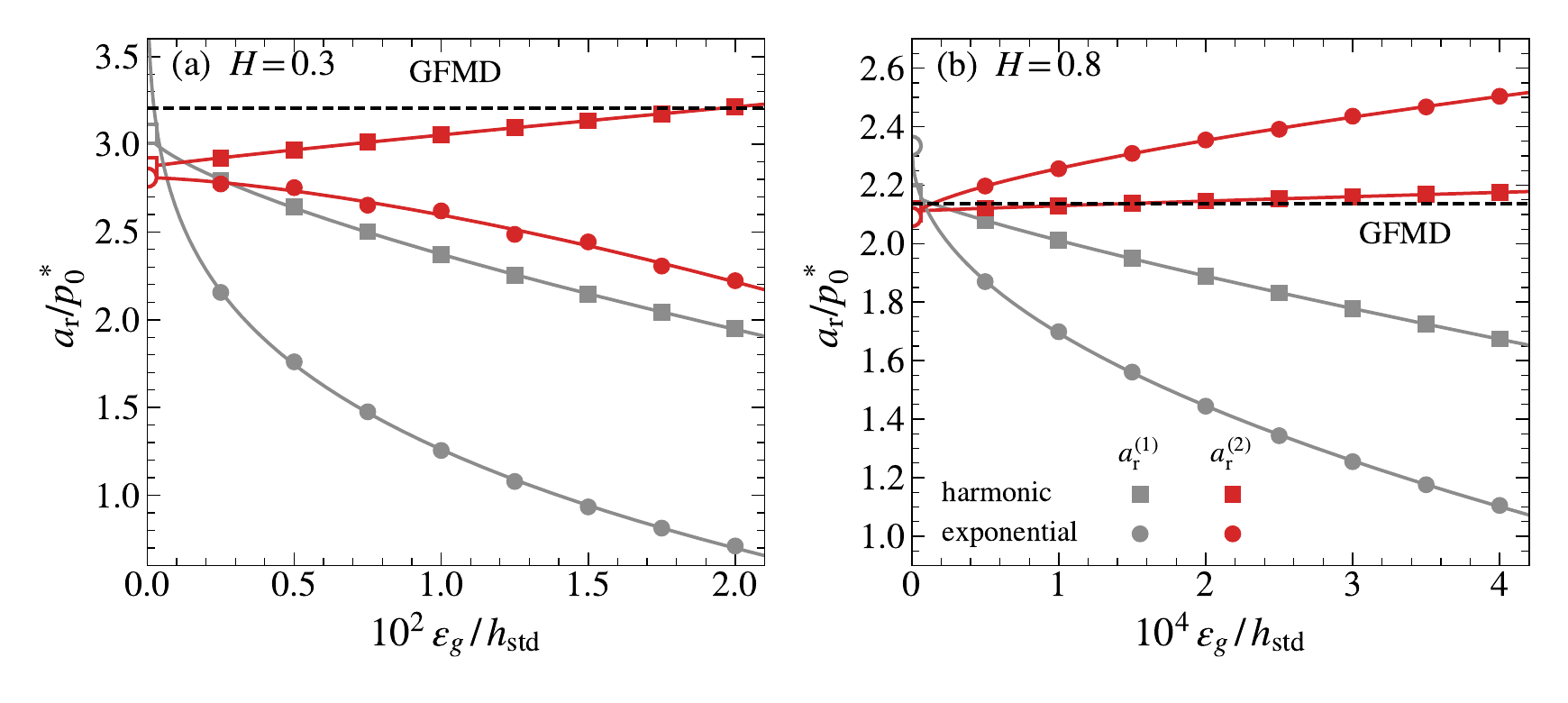}
    \caption{Schemes for the evaluation of contact area. Grey and red symbols are based on the $a_\text{r}^{(1)}$ and $a_\text{r}^{(2)}$ estimators, respectively. 
    Harmonic-overlap-potential data is depicted as squares, while circles indicate the use of the exponential overlap potential. 
    The reference GFMD data, drawn in dashed black lines, were produced using $L/\lambda_\text{r}=1$, $\lambda_\text{r}/\lambda_\text{s}=4096$ at a reduced pressure of $p_0^* = 0.001$, where (a) explores $H=0.3$ and (b) $H = 0.8$.The exponential law is evaluated with $\varepsilon_p = \sqrt{\varepsilon_g}$. Lines are fits $a_\text{r} = a_0 + c\,\varepsilon_g^\beta$, and the open symbols at $\varepsilon_g = 0$ are their limits $a_0$.}
    \label{fig:wall_extrapolation}
\end{figure}

The performance of different estimators and microscopic traction laws for the determination of relative contact areas is explored in Fig.~\ref{fig:wall_extrapolation}.
It reveals that both microscopic traction laws yield closely related contact areas for the estimator $a_\text{r}^{(2)}$.
In contrast, the spectral estimator, $a_\text{r}^{(1)}$, leads to differences between the two.
Since the one based on the harmonic overlap potential produced data closer to the $a_\text{r}^{(2)}$ estimator, we deemed it more favorable and hence used the harmonic overlap potential for production runs. 
For $a_\text{r}^{(2)}$, the two laws extrapolate to the same hard-wall limit to within one to two per cent, so that a sufficiently small $\varepsilon_\text{g}$ makes the choice of the law immaterial for that estimator.

\subsection{Distribution of elastic displacements}
\label{sec:kolmogorov-uel}

The gap PDF does not allow the displacement PDF to be directly calculated.
However, as is demonstrated in the following, the formalism developed for the calculation of the mean gap and the gap PDF is readily adjusted to the displacement field.

For a rigid rough indenter pressed against an elastic flat, the gap, height and displacement are related by 
\begin{equation}
  g(\mathbf{r}) = u(\mathbf{r}) - h(\mathbf{r}),
  \label{eq:gap_decomposition}
\end{equation}
where the elastic displacement is defined relative to the mean height $\langle h \rangle$.
Consequently, 
\begin{equation}
\label{eq:duel}
du = [1-f(g,q)]\, dg,
\end{equation}
so that the term in the square brackets becomes $({2}/{qE^*})\ {\partial p(g,q)}/{\partial g}$.

The remaining treatment of the gap between Eqs.~\eqref{eq:diff_g}--\eqref{eq:kolmogorov_forward}
then carries over, with
\begin{equation}
\label{eq:diff_el}
D_u(g,q) = \left[1/f^2(g,q)-1\right]^2\, D_h(q)
\end{equation}
in place of Eq.~\eqref{eq:diff_g}.
No additional backward equation must be solved, since the current diffusion process is based on the same $p(g,q)$ and $f(g,q)$ functions as that for the gap.
However, $D_u$ depends on the gap rather than on the displacement, so that no closed equation for $\Pr(u)$ exists.

The forward equation must instead be propagated for the joint density $\Phi(g,u|\bar{g};q_0,q)$, whose two increments are both produced by the same $dh$. 
Its initial condition differs from the one used for the gap as well: at $q=q_0$ the surface is still flat, $h\equiv0$, so that gap and displacement coincide,
\begin{equation}
\label{eq:init_el}
\Phi(g,u|\bar{g};q_0,q_0) = \delta(g-\bar{g})\,\delta(u-\bar{g}).
\end{equation}

\section{Numerical methods}
\label{sec:numerical-methods}

Contact mechanics is solved with Green's function molecular dynamics (GFMD)~\citep{Campana2006PRB}, a half-space method in the spirit of \cite{Polonsky1999W}, in which the elastic solid is represented by its surface modes, so that the elastic response is diagonal in reciprocal space.
We use the same code as that described by \cite{Zhou2019PRB}, which is based on the so-called FIRE algorithm~\citep{Bitzek2006PRL}, an efficient (energy) minimization method.
Moreover, any grid point of the elastic counterbody having penetrated into the rigid indenter during a time step is simply placed back to its surface so that the hard-wall constraint is obeyed. 
Points outside the indenter experience no traction. 
The topography of the indenter is chosen as described in Sect.~\ref{sec:model}.
The spectrum is realized exactly, i.e., a height coefficient is set up such that $\tilde{h}(\mathbf{q})=\sqrt{C(q)}\exp{(\mathrm{i}u)}$ where $u$ is a uniform random variable on $[0,2\pi)$. 
Special care must be taken in practice with those modes that do not have a dual partner in common Fourier transform representations, i.e., $q_y = 0$ and $q_y = \pi/\Delta y$, whose relative weight must be halved, as well as with the purely real Fourier modes $(\pi/\Delta x, 0)$, $(0,\pi/\Delta y)$, and $(\pi/\Delta x,\pi/\Delta y)$, for which $u$ is either 0 or $\pi$.

Results on accrued properties (PDFs, contact area, etc) are generally averaged over at least four independent configurations for $H = 0.8$ but fewer for smaller $H$ as those systems are better self-averaging.  
For the analysis of extreme values, surfaces with $H=0.3$ and various ratios of $\lambda_\text{r}/\lambda_\text{s}$ and $L/\lambda_\text{r}$ are used in addition.
In most cases, the elastic surface is first discretized into $2048 \times 2048$ grid points and after relaxation a continuation run with $4096 \times 4096$ or more grid points is performed.
When the quantity of interest did not change by more than 0.1\%, results were considered converged. 

Persson theory was solved following \cite{Almqvist2011JMPS}.
However, in order to reproduce data that Persson privately shared with us using a value of $\gamma=0.4$, we had to proceed as follows:
The correction factor $W$ was applied to the elastic energy when producing the mean gap, but it is reduced to the scale-dependent contact area for the calculation of the displacement spectrum.
Moreover, to match his shared gap distribution function reasonably well, only the non-contact part of the height spectrum, i.e., $(1-a_\text{r}(q,p_0))\, \tilde{C}_{hh}(q)$, entered the calculation
of root-mean-square height on the right-hand-side of their Eq.~(16). 
The data presented here was constructed in this fashion.
However, we used a value of $\gamma = 0.35$, which \cite{Muser2021TL} found to best describe the $\bar{u}(p_0)$ relation. 
Finally, wavenumbers are grouped into $2\times10^3$ logarithmically spaced bands, and $4\times10^3$ for the six-decade spectrum of Sec.~\ref{sec:contact_pressure}, which also apply to the solution of the Kolmogorov theory, described next.

Both Kolmogorov equations are integrated with deterministic, fractional walkers on a non-uniform grid of gaps, whose construction depends on the form of the microscopic traction law. 
The approach was originally introduced under the meaningful name \textit{three-jump process}~\citep{Boyle1986IOJ}, which now goes by the cryptic label \textit{trinomial-tree discretization}.
The idea is as follows:
During a time step, time being, e.g. $q$ in Eq.~\eqref{eq:backward_kolmogorov} or $\tau$ in Eq.~
\eqref{eq:tau_backward}, the walker population on a given grid point is redistributed to its own, a right, and a left neighbor.
This is done such that the first moment is exactly conserved, while the second moment increases according to the local diffusion coefficient, for instance that given in Eq.~\eqref{eq:diff_g}.
Specifically, let $a$ and $b$ denote the distance from a grid point to its left and to its right neighbor and $s^2$ the variance that the current wavenumber band adds to the gap.
A fraction $w_\text{l} = s^2/[a(a+b)]$ of the probability at that point moves to the left neighbor and a fraction $w_\text{r} = s^2/[b(a+b)]$ to the right one, while the remainder stays.
The scheme is stable as long as $w_\text{l} + w_\text{r} \le 1$, which is ensured by splitting a time step into smaller steps whenever the original step violates that condition.
In a forward step, the local diffusion coefficient is that of the originating grid point, while in a backward step each grid point takes the new value $(1-w_\text{l}-w_\text{r})\sigma(g) + w_\text{l}\sigma(g-a) + w_\text{r}\sigma(g+b)$, with the weights evaluated at $g$ itself.
The grid for an exponentially decaying traction, $p_\text{mic} = p_\text{mic}^{(0)}\exp(-g/\varepsilon_g)$ with $p_\text{mic}^{(0)} = \Lambda\bar{G}E^*$ and $\varepsilon_g = 2\times 10^{-4}\,h_\text{std}$, starts at the gap where $p_\text{mic}$ has fallen to $10\,\bar{G}E^*$, that is at $g = \varepsilon_g\ln 2$, where the spacing is $\varepsilon_g/4$. 
From there the spacing grows by five percent from one point to the next until it reaches $h_\text{std}/100$, which it then keeps up to the end of the grid at $g = 8\,h_\text{std}$. 
This takes about a little less than $900$ points total.
Note that the precise choice of the numerical prefactor $\Lambda$ merely shifts the mean displacement in the full GFMD solution, but no finite-$q$ Fourier coefficients~\citep{Campana2006PRB}.
Since a typical contact pressure is of order $E^*G(q_\textrm{s})$, we chose $\Lambda =1$.

Three properties make this discretization attractive here.
First, norm and mean gap are conserved to machine accuracy and no probability can turn negative:
All weights remain positive, because a cell can only give walker population (probability density) away, while a finite-difference discretization has neither property and is prone to ringing if the traction law has kinks.
We observed such ringing during the exploratory phase of this work, while using a traction that discontinuously increased from zero at finite gaps to a value clearly exceeding $E^*G$ at negative gaps. 
\citet{Joe2023JMPS} report solving both equations by finite differences without specifying the scheme but state that the boundary condition needed at small gaps in the backward equation was found by trial and error.
This difficulty does not arise when using a trinomial-tree discretization.
Second, because our grid is self-adjusting with bin sizes smaller than but of order $\varepsilon_g$, reducing $\varepsilon_g$ does not require many more grid-points.
This is because contact pressures exceeding $10E^*G$ have a negligibly small probability of occurring. 
Third, backward and forward integration are dual to each other and agree to five digits, so that each solution checks the other.

An easy-to-implement alternative to solving the forward Kolmogorov equation with a trinomial-tree discretization is a direct sampling of the Wiener process, i.e. the random walks of either gap or displacement with mesh-free walkers.
The diffusion coefficient at the current height or gap can be deduced from interpolating the discrete tension of gap relation that was obtained while solving the backward Kolmogorov equation. 
$N_\text{w}=\mathcal{O}\left(10^6\right)$ walkers subjected to Brownian dynamics provide very good and reasonably fast sampling. 
We pursued this approach during the initial stages of this work but ultimately favored the deterministic solution. 

\section{Results}
\label{sec:results}

\subsection{Spatially resolved fields}

\begin{figure}[hbtp]
    \centering
\includegraphics[width=0.95\linewidth]{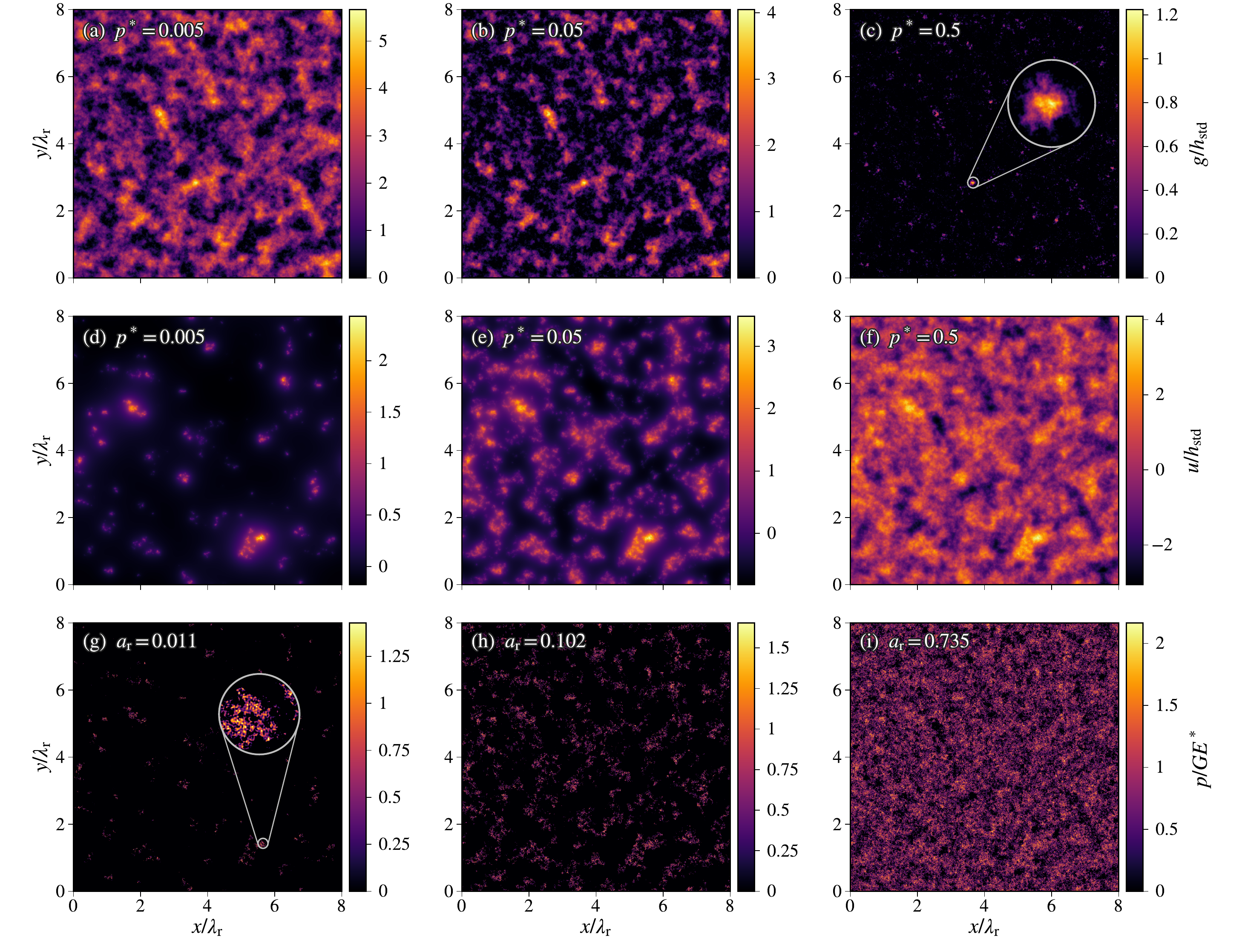}
\caption{\label{fig:gap_disp_press_H0_8}
GFMD results for the gap $g$ (top row), the elastic displacement $u$ (middle
row), and the contact pressure $p$ (bottom row) of a single random realization.
Columns belong to the reduced pressures $p^*$ stated in the top row, while the bottom
row reports the relative contact area {$a_\text{r}$} that they produce.
Gap and displacement are given in units of $h_\text{std}$, the latter relative to its
mean, and the pressure in units of $GE^*$.
The circles in panels~(c) and (g) magnify the local fields eightfold.}
\end{figure}

Before presenting results on aggregate properties, it may be useful to visualize spatially resolved fields.
To this end, Fig.~\ref{fig:gap_disp_press_H0_8} depicts gap, displacement, and pressure, for one of the four investigated default random realizations at three representative mean pressures, that is, one far below the percolation threshold, another one below it and yet another one above it, specifically at $p_0^* = 0.005$, $0.05$, and $0.5$, respectively. 
While the two lower pressures are in the domain, where the linear relation $a_\text{r}\approx 2 p_0^*$ holds quite well, it breaks down at the highest pressure, where $a_\text{r}(p_0^*=0.5) \approx 0.735$.
The simulations were run with $8{,}192\times 8{,}192$ grid points, of which only every eighth point is drawn in each direction, without averaging over the omitted ones.

Fig.~\ref{fig:gap_disp_press_H0_8} reveals that gap and displacement are locally anticorrelated, although their means are identical, $\bar{u}=\bar{g}$, since $g = u - h$ with the reference displacement located at the mean height, which is set to $\bar{h}=0$.
Dark areas, indicating small values, in panels  (a--c) are located where panels (d--f) show bright colors, which indicate large values, and vice versa.
For example, the displacement and thus low-P\'eclet number temperature is highest on the highest asperity, located near $\mathbf{r}_\text{h}\approx (5.6,\,1.4)\,\lambda_\text{r}$, that is, at the contact patch magnified in panel~(g),
where the gap is obviously minuscule.
Conversely, displacement is very small near the deepest valley, located near $\mathbf{r}_\text{l}\approx (3.7,\,2.8)\,\lambda_\text{r}$, where the gap takes its largest value of $5.7\,h_\text{std}$, while the displacement is merely $-0.04\,h_\text{std}$.

Fig.~\ref{fig:gap_disp_press_H0_8} also reveals how much displacement and thus flash temperatures are spatially smeared out with respect to the highly-structured pressure field. 
While contact pressures are highly localized near the highest asperity for $p_0^*=0.005$, the temperature rise near $\mathbf{r}_\text{h}$ is much more spread out and therefore visible even without a zoom in.

\subsection{Mean gap and gap distribution}
\label{sec:mean_gap_and_gap_pdf}

\begin{figure}[hbtp]
    \centering
\includegraphics[width=0.75\linewidth]{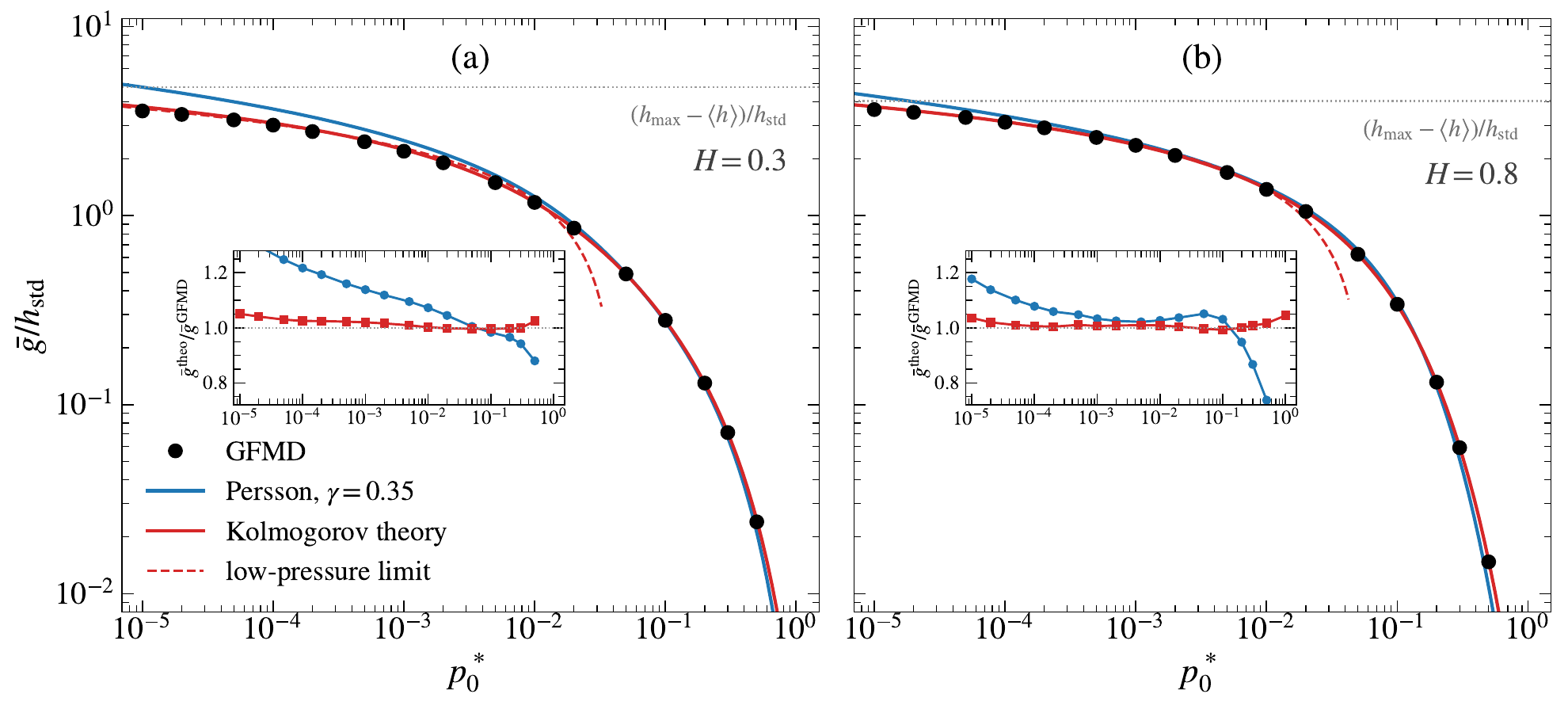}
    \caption{Comparison of GFMD results for the mean-gap (symbols) to Persson and Kolmogorov theories, depicted in blue and red lines, respectively for (a) $H=0.3$ and (b) $H = 0.8$. The gray dotted lines mark the maximum height of the single realization from which the spectrum is taken, $(h_\text{max}-\langle h\rangle)/h_\text{std}$. The red dashed lines depict the low-pressure asymptotes from Eq.~\eqref{eq:gap_of_load_kolmogorov}.
    The insets show the ratio of theory over numerical data.}
    \label{fig:mean_gap}
\end{figure}

As aggregate properties, we first explore those observables for which the Kolmogorov theory has previously been tested, that is, the mean gap as a function of pressure, $\bar{g}(p_0)$, and the PDF of the normalized gap, $\Pr(g/h_\text{std})$.
To this end Fig.~\ref{fig:mean_gap} confirms the previous finding~\citep{Joe2022TL,Joe2023JMPS} of the Kolmogorov theory predicting an extremely accurate $\bar{g}(p_0^*)$ dependence. 
For both investigated Hurst exponents, $H = 0.3$ and $H = 0.8$, relative errors remain below 2\% in a broad pressure window, $2\cdot 10^{-5} < p_0^* < 0.2$, i.e., at pressures below the percolation threshold but large enough for finite-size effects to be irrelevant.
In fact in most of that domain, errors remain even below 1\%.
Persson theory is also very good, but its systematic deviations from the GFMD data extend over a much broader pressure range than those of the Kolmogorov theory: 
they amount to approximately {$+20\%$} at $p_0^*=10^{-5}$ and to {$-26\%$} at $p_0^*=0.5$ for $H=0.8$ and $-4\%$ for $H = 0.3$.
For Persson theory, the optimum value in the given comparison would have been closer to {$\gamma = 0.3$} rather than $\gamma = 0.35$.
We chose the latter value, because it is the smallest literature value for $\gamma$ that we are aware of~\citep{Muser2021TL}. 
Moreover, it highlights more clearly that the low-pressure asymptote in Persson's theory, $\bar{g} \propto -\ln p_0^*$, overestimates the mean gap while the 
$\bar{g}=h_\text{std}\sqrt{2\ln(\alpha G_\text{r} E^*/2p_0)}$ relation of the Kolmogorov theory is highly accurate. 

We conclude that the maximum surface temperature excess at small Péclet-numbers can be accurately predicted via 
\begin{equation}
\label{eq:t_max_analytical}
\Delta T_\text{max} 
\approx
\frac{c_\text{h} E^* h_\text{std}}{2\kappa_Q} 
\left(2\sqrt{\ln (c_H\, q_\text{r}L)}  - \sqrt{2 \ln\left( \frac{\alpha G_\text{r} E^*}{2p_0}\right) }\right),   
\end{equation}
where the approximation is valid at small squeezing pressures $p_0 \lesssim \alpha G_\text{r} E^*/10$.
Again, for a large Hurst exponent of $H = 0.8$, both numerical constants, $c_H$ and $\alpha$, turn out to be modest in size, namely $c_H = 1.3$, as stated in Sect.~\ref{sec:max_height}, and $\alpha = 0.47$, which has to be read off the numerical solution.
Of course, $\Delta T_\text{max}=0$ is a lower bound, which must only be invoked at extremely small squeezing pressures. 

\begin{figure}[hbtp]
    \centering
\includegraphics[width=0.75\linewidth]{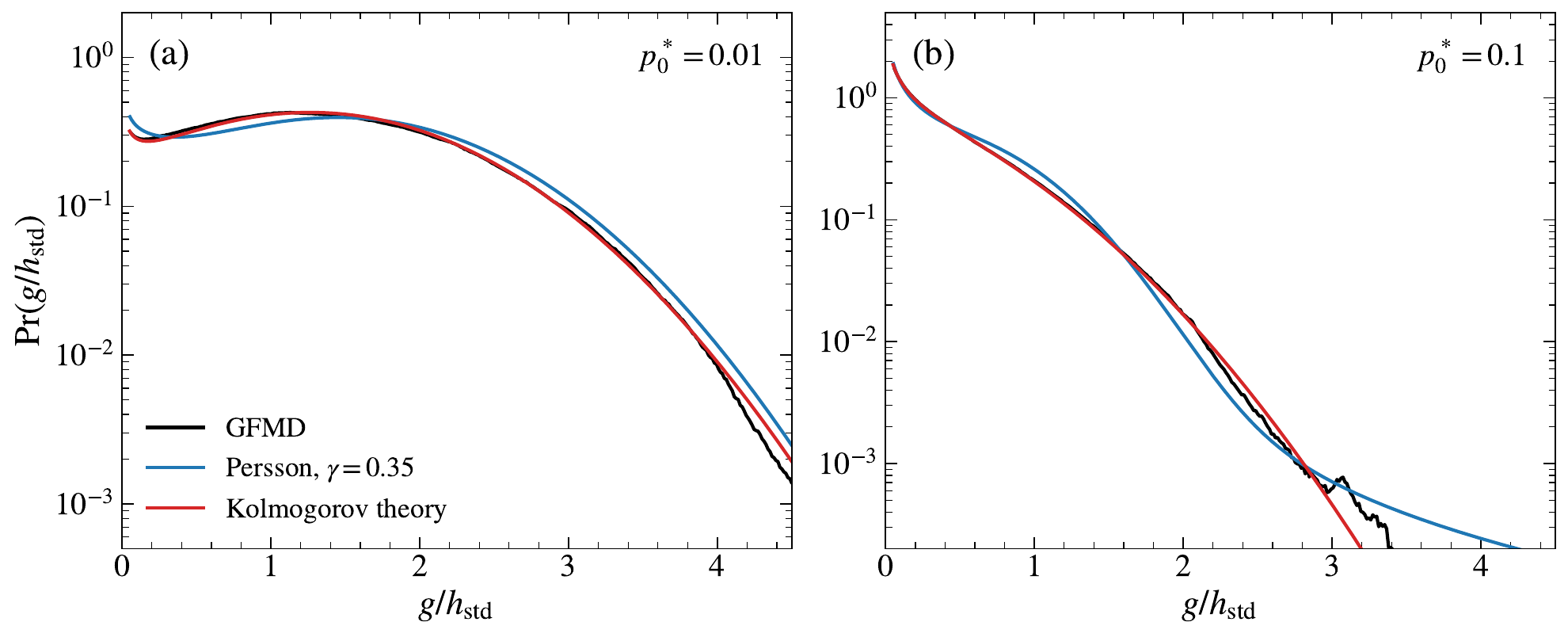}
    \caption{Comparison of GFMD results (black lines) for the gap distribution function, $\Pr(g/h_\text{std})$, to Persson and Kolmogorov theories, depicted in blue and red lines, respectively. Panel~(a) is for $p_0^*=0.01$, panel~(b) for $p_0^*=0.1$. Gaps are normalized to $h_\text{std}$.}
    \label{fig:gap_pdf}
\end{figure}

Fig.~\ref{fig:gap_pdf} further corroborates the previous assessments of Kolmogorov theory outperforming Persson theory~\citep{Joe2017TI,Joe2018JMPS,Joe2022TL,Joe2023JMPS,Joe2026PRE}.
The Kolmogorov theory reproduces the PDF down to a rather small probability density of $\Pr(g/h_\text{std})=0.001$ extremely well.

At small $\Pr(g/h_\text{std})$, simulations may well suffer from finite-size effects as well as from averaging over a finite number of random realizations. 
First, any finite system terminates in a minimum, which yields a van-Hove singularity in the PDF at that minimum.
Second, averaging over merely four samples does not smear out that singularity effectively.

In contrast, Persson theory develops a broad shoulder in $\Pr(g)$ at large gaps for $p_0^*=0.1$.
It builds up right in the beginning when the first roughness components are added to the calculation: the regions dropping out of contact at that stage are the deepest valleys, and they are assigned gaps of several $h_\text{std}$ once and for all.
A similar behavior is observed for $p_0^*=0.01$, however, the shoulder then sits near $5\,h_\text{std}$ at a PDF of $4\times10^{-4}$, which is outside the domain shown.
Explaining the presence of the shoulder is a minor detail, which would require a deeper analysis of the relevant equations in a work focusing on the Kolmogorov theory. 

\subsection{Contact pressure and relative contact area}
\label{sec:contact_pressure}

\begin{figure}[hbtp]
    \centering
    \includegraphics[width=0.75\linewidth]{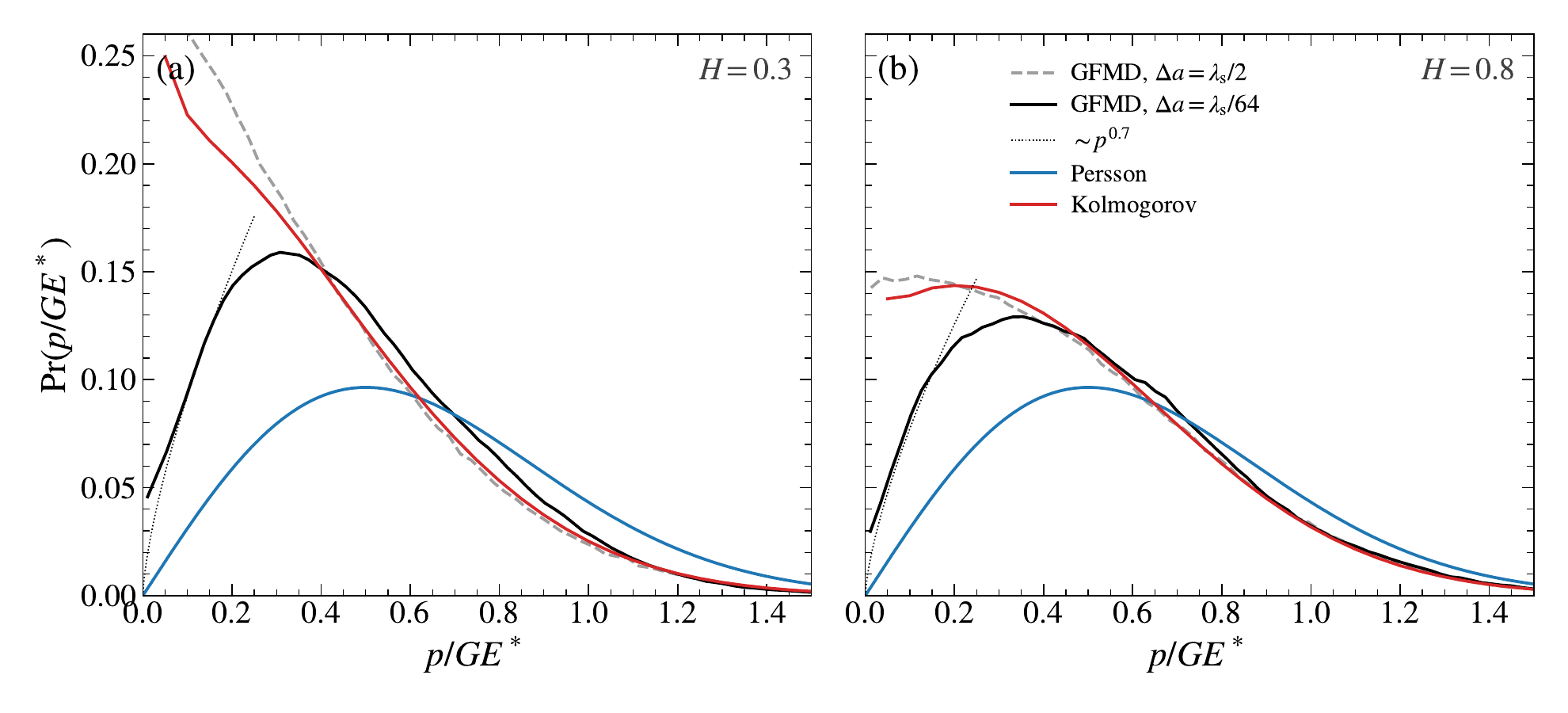}
    \caption{\label{fig:press_area}
    Pressure distribution at $p_0^* = 0.05$ as obtained with a low- (grey dashed line) and a high-resolution (black solid line) GFMD simulation. The dotted lines present a $p^{0.7}$ power law. Predictions by Kolmogorov and Persson theory are depicted by red and blue lines, respectively. Panel (a) is based on a $H = 0.3$ surface, (b) on $H = 0.8$.
    The highly-resolved GFMD simulation was conducted using $L/\lambda_\text{r}=1$ and a discretization of $8192\times 8192$.
    The low-resolution simulation is the default system, $L/\lambda_\text{r}=8$ with $2048\times 2048$ grid points, i.e., $\Delta a = \lambda_\text{s}/2$.
    }
\end{figure}

Previous studies do not seem to have exploited the possibility to extract the contact pressure PDF as well as estimates for the contact area from the Kolmogorov theory.
This omission will be closed next. 
To this end, Fig.~\ref{fig:press_area} shows that the Kolmogorov theory predicts $\Pr(p)$ impressively close to those obtained with GFMD at the $q_\text{s}$-scale of resolution, i.e., as long as the elastic body has no modes with wavenumbers (substantially) exceeding $q_\text{s}$.
Unlike Persson theory, where $\Pr(p/p_0^*)$ depends merely on $p_0^*$ but not on the Hurst roughness exponent, the Kolmogorov theory clearly reproduces different trends for small ($H = 0.3$) and large ($H = 0.8$) Hurst  exponents. 

$\Pr(p,q=q_\text{s})$ strongly increases with decreasing $p$ for $H = 0.3$ but not for $H=0.8$, where the distribution is flat at small $p$. 
The reason is that the relative weight of long wavelength roughness is greater for smaller $H$.
As a consequence, true contact of smaller-$H$ surfaces decomposes into smaller patches, which increases the relative weight of near-contact-edge and thus low-pressure points.
While the Kolmogorov theory reproduces this trend, it does underestimate slightly the number of low-pressure points of the low-resolution simulation, clearly more so for $H = 0.3$ than for $H = 0.8$, which is why it will underestimate the relative contact area at small $H$ and likely the more so the lower the pressure. 

Restricting the resolution of the modes in the elastic body to those needed to construct the roughness is actually meaningful, since nature discretizes elasticity with a mesh of atomic dimension.
To the best of the author's knowledge, no experimental height spectrum has been reported that was self-affine up to $q_\text{s}$ of clearly (inverse) super-atomic dimensions and then suddenly dropped to a small value for larger wavenumbers.
Thus, one may well argue that it is a strength of the Kolmogorov theory to properly reproduce the low-resolution GFMD results rather than a weakness to approach those GFMD results that can be said to have sub-atomic resolution.
Of course, $\lambda_\text{s}$ does not have to lie at the atomic scale, in which case, however, an effective load-displacement law can be used as microscopic traction law, which was obtained either numerically with Kolmogorov theory or through direct numerical simulation using a realistic microscopic interaction. 

Notwithstanding what has just been said, it is certainly legitimate to explore if a theory is able to predict the true microscopic pressure distribution if the roughness spectrum had a hard short-wavelength cutoff $\lambda_\text{s}$ at a super-atomic scale.
At present, we do not see a way to correct the Kolmogorov theory for this task.
Persson theory has the opposite issue as the Kolmogorov theory. 
It implicitly solves the contact mechanics at the smallest scale as a continuum problem.
This produces reasonably accurate pressure PDFs
and allows the Gaussian tails in $\Pr(p)$ to be rationalized.
Yet it fails to address situations, where the short wavelength cutoff is close to an atomic scale. 
In addition, the theory does not converge to the GFMD data, even as GFMD approaches the continuum limit.
It always predicts $\Pr(p) \propto p$ asymptotics for small $p$, when in fact a detailed extrapolation to infinitesimally fine discretization,  $\Delta a \to 0$, revealed $\Pr(p) \propto p^\beta$ with $\beta \approx 0.7$~\citep{Dapp2014JPCM}. 
The finest discretization used here is fine enough to start revealing this asymptotic behavior. 

\begin{figure}[hbtp]
    \centering
    \includegraphics[width=0.85\linewidth]{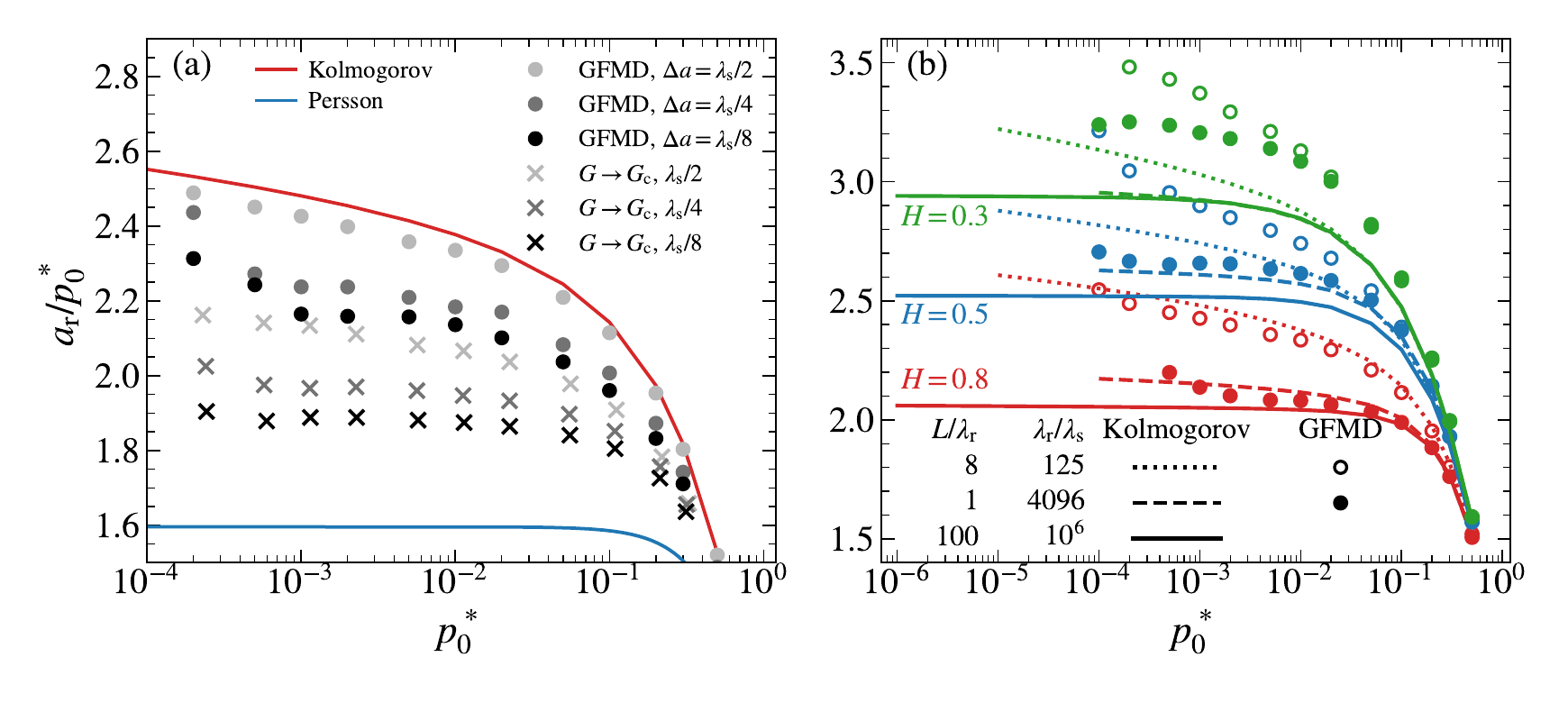}
    \caption{\label{fig:contact_area}
    (a) Relative contact area $a_\text{r}$, divided by the reduced pressure $p_0^*$, as a function of $p_0^*$. 
    Circles are GFMD results for three discretizations, $\Delta a = \lambda_\text{s}/2$ (light grey), $\lambda_\text{s}/4$ (dark grey), and $\lambda_\text{s}/8$ (black).
    Crosses repeat all three GFMD data sets with the pressure measured in units of $G_\text{c}E^*$ instead of $GE^*$, where $G_\text{c}$ is the rms height gradient taken over the contact points alone.
    Lines show Persson theory (blue) and the Kolmogorov theory (red), whose contact area is taken as $a_\text{r}^{(2)}$, i.e., the integral over $\Pr(p)$ above $10^{-3}GE^*$, in both panels.
    (b) Effect of the spectral breadth for three Hurst exponents, $H = 0.3$ (green), $H = 0.5$ (blue), and $H = 0.8$ (red). Lines show the Kolmogorov theory, symbols GFMD. The table in the panel assigns the box size $L/\lambda_\text{r}$ and the spectral breadth $\lambda_\text{r}/\lambda_\text{s}$ to line style and symbol.
    }
\end{figure}

The relative contact area is nothing but the integral over $\Pr(p)$ over (sufficiently) positive pressures. 
Fig.~\ref{fig:contact_area} shows the results for the simulated spectrum in panel~(a) for an $H=0.8$ surface and, in panel~(b), for three Hurst exponents and three spectral widths, the broadest of which extends over six decades in wavenumber.
Panel (a) reveals that the Kolmogorov theory closely traces the lowest-resolution GFMD simulation, $\Delta a = \lambda_\text{s}/2$, over the entire pressure range.
Increasing the resolution in the GFMD calculation makes the contact area approach a value in the continuum limit, $\varepsilon_\text{c}\equiv \Delta a/\lambda_\text{s} \to 0$, roughly obeying the 
$\varepsilon_\text{c}^{2/3}$ scaling of the discretization corrections identified by \cite{Prodanov2013TL}.
At the highest resolution, i.e., for the smallest $\varepsilon_\text{c}=1/8$, the $a_\text{r}/p_0^*$ ratio has noticeably reduced its slope over an extended low-pressure domain.  
This effect is even more pronounced, see also \citep{vanDokkum2018TL,Zhou2020FME}, when $p_0^*=p_0/GE^*$ is determined using the rms-height gradient over true contact rather than over the entire indenter surface.
Neither of these two corrections, however, brings the GFMD data as close to Persson theory as the Kolmogorov theory comes to the low-resolution data.

For smaller $H$, Kolmogorov theory does not reproduce the reference data quite as accurately as for $H = 0.8$, as evidenced in Fig.~\ref{fig:contact_area}.
However, all trends are reproduced also for the newly investigated Hurst exponents, $H = 0.3$ and $H = 0.5$, and for the new ratios $L/\lambda_\text{r} = 1$ and $\lambda_\text{r}/\lambda_\text{s} = 4096$.
In each case, $\kappa$ becomes smaller and flatter than at the default ratios when increasing $\lambda_\text{r}/\lambda_\text{s}$, although the simultaneous decrease in $L/\lambda_\text{r}$ counteracts this effect~\citep{Prodanov2013TL}.
The pressure at which default and new ratios start to deviate --- open versus closed circles, dotted versus dashed lines --- also agrees very well. 

Being able to accurately reproduce at little cost the area of load dependence for medium-sized systems allows us to re-engage with the discussion of whether the ratio $a_\text{r}/p_0^*$ becomes constant at small pressure. 
\citet{Yastrebov2015IJSS} questioned this, while other numerical studies, see, e.g., \citet{Prodanov2013TL}, \citet{vanDokkum2018TL}, and \citet{Zhou2020FME} supported the suggestion by \citet{Persson2001JCP} that $a_\text{r}/p_0^*$ effectively becomes a constant. 
Given the excellent reproduction of the pressure PDF by the Kolmogorov theory and its ability to closely reproduce the $\kappa(p_0^*)$ dependence in a medium-sized system, one can re-address this question for a system of macroscopic dimension.
This is done in panel (b) of Fig.~\ref{fig:contact_area}, with $L/\lambda_\text{r} = 100$ and $\lambda_\text{r}/\lambda_\text{s} = 10^6$, a breadth that measured surfaces do reach~\citep{Gujrati2018}.
In this calculation, $\kappa\equiv a_\text{r}/p_0^*$ changes by less than 1\% between $p_0^* = 10^{-6}$ and $10^{-2}$.
The obtained value of $\kappa(H=0.8) \approx 2.06$ is on par with the value $\kappa = 2.2$ reported in the pioneering work of \citet{Hyun2004PRE}.
They also abstained from discretizing their calculation to sub-atomic scale, while using a larger $\lambda_\text{r}/\lambda_\text{s}$ but smaller $L/\lambda_\text{r}$ than we do, specifically, 256 and 1 vs. 125 and 8. 

\subsection{Displacement distribution and spectra}
\label{sec:disp}

\begin{figure}[hbtp]
    \centering
\includegraphics[width=0.85\linewidth]{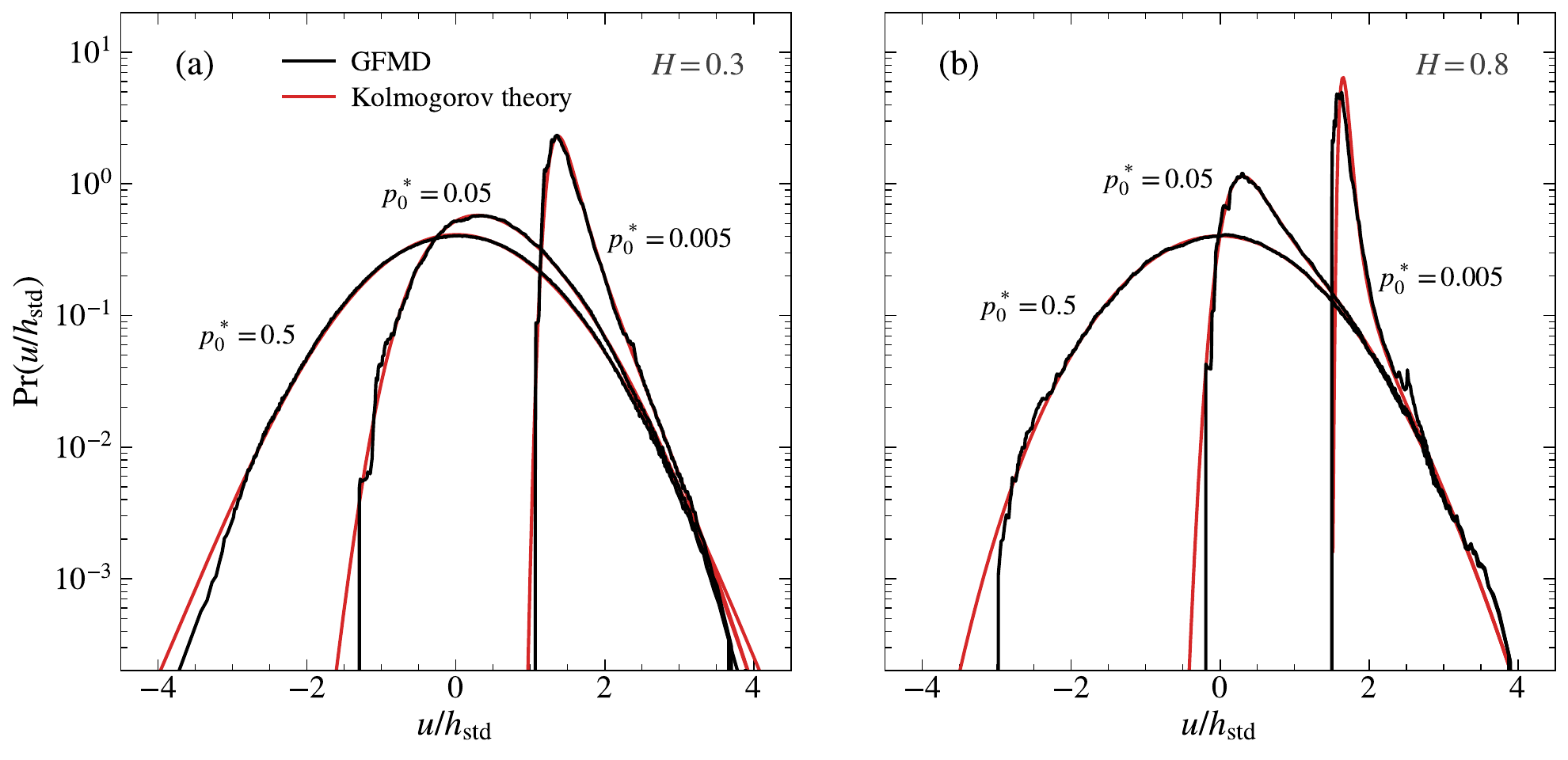}
    \caption{Displacement PDF, $\Pr(u/h_\text{std})$ as obtained from GFMD simulations (black lines) and Kolmogorov theory (red lines) at three selected pressures and two Hurst exponents, (a) $H = 0.3$ and (b) $H = 0.8$.}
    \label{fig:disp_pdf}
\end{figure}

We now turn to the analysis of displacements and focus henceforth on Kolmogorov theory. 
Fig.~\ref{fig:disp_pdf} reveals that it also produces $\Pr(u)$ with the highest accuracy for both investigated Hurst exponents and the three pressures representative for very high, medium and very low values. 
It may be useful to keep in mind that $\Pr(u) \to \delta(u-h_\text{max})$ at a marginally positive nominal contact pressure, since the undeformed reference configuration is constructed such that its (mean) height vanishes. 
As points come into contact with increasing pressure, their PDF traces the near-Gaussian distribution of the indenter. 
At full contact, height and displacement PDFs coincide. 
At the smallest investigated pressure, $p_0^* = 0.005$, points in non-contact still find themselves in a relatively sharp peak near $u \approx 1.5\,h_\text{std}$.
However, their distribution is already substantially smeared out at $p_0^* = 0.05$, where the displacement PDF lies above that of the height over roughly two standard deviations, for both $H = 0.3$ and $H = 0.8$.

\begin{figure}[hbtp]
    \centering
\includegraphics[width=0.85\linewidth]{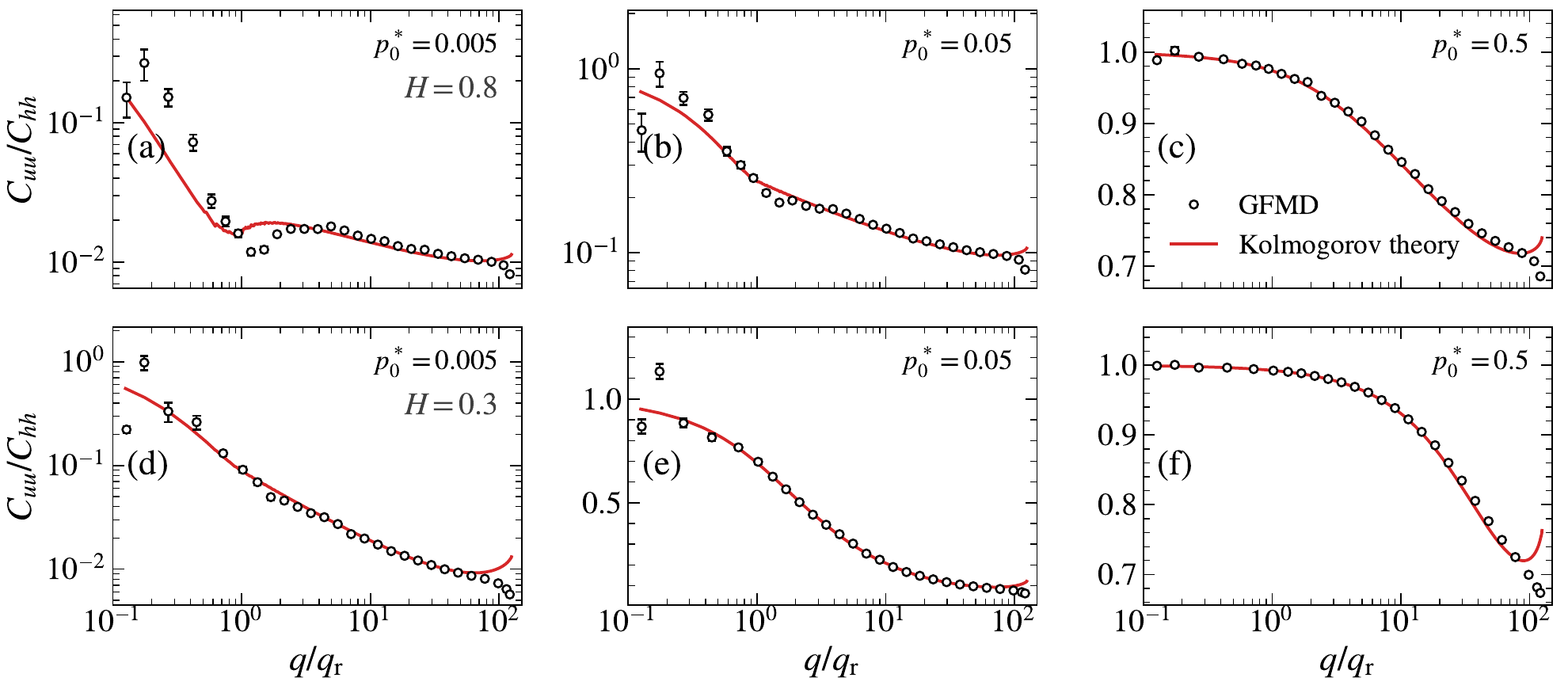}
    \caption{Displacement spectra, $\tilde{C}_{uu}(q)$ as obtained from GFMD simulations (black lines) and Kolmogorov theory (red lines) at three selected pressures and two Hurst exponents, (a) $H = 0.3$ and (b) $H = 0.8$.}
    \label{fig:disp_spec}
\end{figure}

The last test of Kolmogorov theory concerns the displacement spectrum $\tilde{C}_{uu}(q)$, which it also reproduces impressively as evidenced in Fig.~\ref{fig:disp_spec}. 
Only a few, quite minor deficiencies can be observed.
First, the spectrum bends up as the large wavevector cutoff, $q_\text{s}$ is approached, which is opposite to the behavior revealed by the GFMD reference spectra.  
Next, the theory tends to underestimate the $\tilde{C}_{uu}/\tilde{C}_{hh}$ ratio at very small wavevectors, most noticeably for $H = 0.8$ at the lowest pressure, where it falls short of the GFMD reference by close to 40\% on average in the rolloff domain. Only few modes contribute to each band at these wavevectors, so that the reference itself carries uncertainties of 10 to 50\%. 
Persson's theory, which is not shown explicitly, errs in the opposite direction and  more strongly: it produces values very close to unity up to relatively large pressures. 
Finally, the transition from the rolloff to the self-affine branch at $q = q_\text{r}$ is not perfectly reproduced for the $H = 0.8$ surface at very low pressures.
Nonetheless, these are truly minor, indeed impressively small deviations from the GFMD simulations.
We also note that the spectral features of $\tilde{C}_{uu}(q)$ barely change when the elastic body is resolved with modes of wavelengths less than $\lambda_\text{s}$, i.e., when moving from $q_\text{max}=2\, q_\text{s}$ to $q_\text{max}=8\, q_\text{s}$, changes in the domain $[0,q_\text{s}]$ barely exceed the line width of the lines drawn in Fig.~\ref{fig:disp_spec}. 
This is one more indication that resolving sub-$\lambda_\text{s}/2$ features may be of lesser need than many, the author of this paper included, previously thought. 

The displacement spectra contain the displacement ACF via a Fourier transform, as well as other spectra or cross spectral densities that follow from them.
The stress ACF is of particular interest, among other reasons because it contains information on the size of typical contact patch radii.
They are reached where $C_{\sigma\sigma}(\Delta r)/a_\text{r}$ has decayed to the square of the pressure at which contact percolates, which, for an elastic contact is obtained near a relative contact area of $a_\text{r}\approx 0.42$~\cite{Dapp2012PRL}, i.e., near ${p_\text{t}^*}^2$ with a reduced percolation pressure of $p_\text{t}^* \approx 0.2$~\cite{Muser2018L}.

\begin{figure}[hbtp]
    \centering
\includegraphics[width=0.85\linewidth]{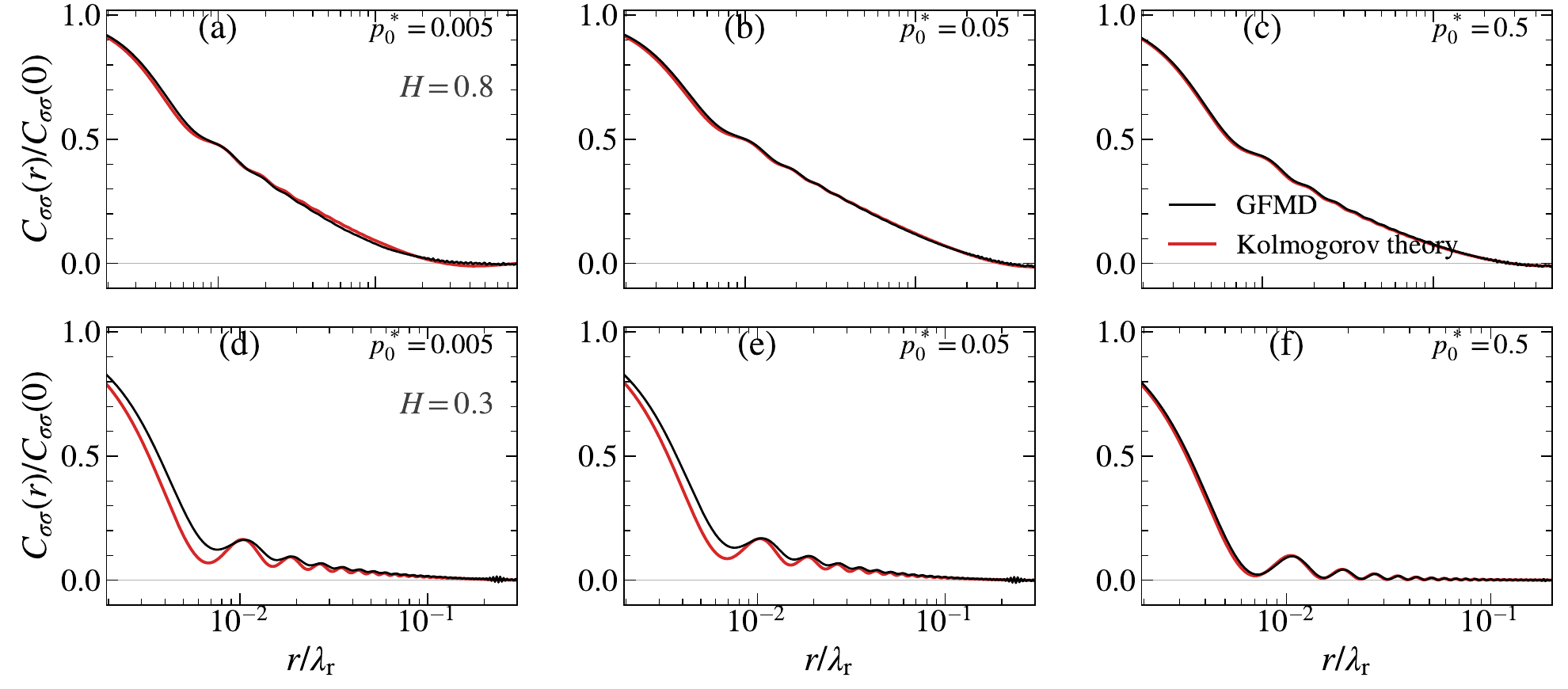}
    \caption{Autocorrelation function of the contact stress, $C_{\sigma\sigma}(r)/C_{\sigma\sigma}(0)$, as obtained from GFMD simulations (black lines) and Kolmogorov theory (red lines), for $H = 0.8$ in the top row and $H = 0.3$ in the bottom row, at the same three pressures as in Fig.~\ref{fig:disp_spec}.  Both follow from $C_{\sigma\sigma}(q) = (E^*q/2)^2\,C_{uu}(q)$, where the sum is restricted to $q \le q_\text{s}$.  
    }
    \label{fig:stress_acf}
\end{figure}

\section{Conclusions}
\label{sec:conclusions}

This work has solidified previous assessments that the so-called Kolmogorov theory is, indeed, an enhancement of Persson theory. 
In addition to what \citet{Joe2026PRE} recently summarized as the abilities of the theory, this article provides
(i) two ways of computing the microscopic contact area, which closely agree with each other, one of which corresponds to a scale-dependent contact area,
(ii) gap spectra, from which displacement and other spectra as well as cross-spectral densities follow, and with them the respective auto- and cross-correlation functions, e.g., a stress--temperature cross-correlation function, which is useful in the computation of contact-averaged temperatures,
(iii) displacement PDFs, from which temperature distributions at small Péclet numbers can be read off.
The latter could be achieved because we found 
(iv) a way to accurately estimate the expected maximum height of a randomly rough surface as a function of system size. 

Overall,  discrepancies between theory and numerical GFMD simulations, which are free of systematic errors within the model assumptions, are reduced by an order of magnitude. 
For example, the mean gap predicted by the Kolmogorov theory deviates from the GFMD reference by 1.2\% at $H = 0.8$ and 1.7\% at $H = 0.3$, where Persson theory deviates by 10.4\% and 13.5\%. The gap distribution is reproduced with an rms deviation in $\ln \Pr(g)$ of 0.030 against Persson's 0.132 at $p_0^* = 0.01$, and the relative contact area to within one to two per cent at $H = 0.8$.
Moreover, unlike Persson theory, which yields a $\Pr(p/p_0^*)$ that is independent of the Hurst exponent, the Kolmogorov theory captures how the pressure distribution depends on $H$, and with it an $H$-dependent proportionality constant $\kappa = a_\text{r}/p_0^*$.

The Kolmogorov theory reproduces the GFMD results obtained at the lowest resolution, 
$\Delta a = \lambda_\text{s}/2$, rather than the continuum limit. 
Since nature discretizes elasticity on a lattice of atomic dimension, this is arguably the pertinent reference, so that what might be read as a deficiency is an advantage.
Of course, $\lambda_\text{s}$ can be at a super-atomic scale, in which case, however, one may well provide the gap-load relation from smaller scales via computational homogenization. 
Nonetheless, a hard short-wavelength cutoff at a super-atomic $\lambda_\text{s}$ remains beyond the theory.
Moreover, contact-area predictions at smaller Hurst exponents, in particular for $H < 0.5$, are of lower quality than those at the larger and in general more relevant Hurst exponents just below unity. 

In the future, it will be possible to port other aspects of Persson's original contact-mechanics theory to the Kolmogorov extension.
In this work, we have started doing this for flash-temperature estimates at low Péclet numbers. 
Large Péclet numbers can be treated similarly, since their treatment requires no more than the displacement spectra. 
Plasticity, too, can be easily accounted for, at least in a rudimentary fashion, e.g., by capping the slope of the overlap interaction potential, that is, the local traction, at the hardness.
Assuming that more quantities can be deduced with a similar accuracy as those investigated in this work, the need for brute-force computation might be strongly mitigated at least for linear or quasi-linear models as those investigated here.

\section*{Acknowledgements}

We thank B.~N.~J. Persson for providing us with reference calculations, which allowed us to validate  our implementation of his theory.

\bibliographystyle{elsarticle-harv}
\bibliography{main}

\end{document}